\documentclass[manuscript,nonacm]{acmart}
\usepackage{subfiles}
\usepackage{subcaption}
\usepackage{multirow,longtable,booktabs,array}
\usepackage{ragged2e}
\usepackage{soul}
\usepackage{tikz}
\usetikzlibrary{arrows.meta,positioning,shapes.multipart}
\usepackage{graphicx}
\usepackage{tabularx}
\newif\ifcleanversion
\cleanversiontrue   % clean PDF
\ifcleanversion
  \usepackage[final,commandnameprefix=ifneeded]{changes}
\else
  \usepackage[draft,commandnameprefix=ifneeded]{changes}
\fi
\setdeletedmarkup{\textcolor{red}{\sout{#1}}}
\AtBeginDocument{%
  }

\setcopyright{none}

\begin{document}

%\title{Unveiling Financial Abuse of Older Adults: Insights from Real-World Cases}
\title[Older Adult Financial Abuse]{Beyond Fraud Detection: Understanding Older Adult Financial Abuse and Consequences through Consumer Complaint Narratives}

\thanks{%
\textcopyright~2027 Copyright held by the owner/author(s).
This is the author's accepted manuscript of a paper accepted for publication in the Proceedings of the 2027 CHI Conference on Human Factors in Computing Systems (CHI '27), Pittsburgh, PA, USA. The definitive version will be available at \url{https://doi.org/10.1145/3856830.3875924}.
}

\author{Protik Dey}
\affiliation{%
  \department{Computer Science}
  \institution{University of Texas at San Antonio}
  \city{San Antonio}
  \state{Texas}
  \country{United States}
}
\email{protik.dey@utsa.edu}

\author{Abhinaya Sai Tanmai Guduru}
\affiliation{%
  \department{Computer Science}
  \institution{University of Texas at San Antonio}
  \city{San Antonio}
  \state{Texas}
  \country{United States}
}
\email{abhinaya.guduru@my.utsa.edu}

\author{Tousif Ahmed}
\affiliation{%
  \department{Devices \& Services}
  \institution{Google}
  \city{Mountain View}
  \state{California}
  \country{United States}
}
\email{ahmedtousif@google.com}

\author{Taslima Akter}
\affiliation{%
  \department{Computer Science}
  \institution{University of Texas at San Antonio}
  \city{San Antonio}
  \state{Texas}
  \country{United States}
}
\email{taslima.akter@utsa.edu}

\renewcommand{\shortauthors}{Dey et al.}

\begin{abstract}
  Older adult financial abuse is a pervasive yet underexplored problem shaped not only by fraud, but also by social relationships, institutional procedures, and digital financial systems. We analyze complaint narratives submitted to the U.S. Consumer Financial Protection Bureau (CFPB) to examine how financial abuse involving older adults is reported and experienced. Using an LLM-assisted curation pipeline followed by human validation, we identified 3,832 relevant complaints and qualitatively analyzed 1,500. Our analysis develops a complaint-based taxonomy spanning delegated financial authority, public benefits, late-life needs, account disruptions, debt and lending exploitation, and fraud. Across these categories, institutional barriers, digital-first service models, fragile delegated access, and information asymmetries often enabled, compounded, or prolonged abuse. We show how older adult financial abuse emerges through interactions among social, technological, and institutional systems and derive design implications for safer delegation, clearer risk communication, accessible support, and lower-burden financial recourse.
\end{abstract}




\maketitle

\section{Introduction}
    \label{sec:into}
    Older adults, often defined as individuals aged 60 years and above, constitute a rapidly growing segment of the global population due to increasing life expectancy and declining birth rates~\cite{united2021ageing, makita2021ageing}. As the older adult population grows, financial abuse affecting them has become an increasingly urgent concern. The \added{Consumer Financial Protection Bureau (CFPB)~\cite{cfpb2023}} reported that financial firms recorded over 3.4 billion U.S. dollars in elder financial abuse in 2022, a 10\% increase from the prior year alone. \citet{weissberger2020functional} report that U.S. older adults lose at least 36.5 billion U.S. dollars annually to financial scams and fraud. Given that only an estimated 1 in 25 cases of such abuse is reported~\cite{dong2012advancing}, this issue demands more urgent attention and effective prevention strategies.

Older adult financial abuse encompasses the illegal or improper use of their funds, property, or assets~\cite{nguyen2021perceived}. It can include theft, scams, investment fraud, impostor schemes, misuse of financial authority, and undue influence by trusted individuals such as family members or caregivers \citep{maryam2022broken,faradonbeh2024analysis}. Prior literature also uses related terms such as \textit{financial exploitation} and \textit{financial fraud}, sometimes distinguishing them according to the relationship between the older adult and the person causing harm; for example, exploitation often involves trusted individuals, whereas fraud more commonly involves strangers \citep{deliema2018elder}. In this paper, we use \textit{financial abuse} as an umbrella term encompassing these forms of financial harm.

While some prior research examined these forms of abuse through case studies and institutional reports~\cite{peterson2014financial}, much of the existing prevention infrastructure centers on transaction-level fraud detection~\cite{rodriguez2022natural, yazawa2024detecting}. Such approaches are important for identifying suspicious financial activity, but they may not fully capture the relational and institutional conditions through which financial abuse can occur. In later life, financial activities can involve assistance from family members, caregivers, or other individuals with delegated authority~\cite{latulipe2022unofficial,barber2025beyond}. These arrangements are necessary for financial support for older adults, but they can also complicate conventional distinctions between authorized and unauthorized activity. Older adult financial abuse may therefore be shaped not only by fraudulent transactions, but also by coercion, undue influence, or institutional dispute processes~\cite{deliema2018elder, ueno2021mild}.

At the same time, HCI has argued against framing ageing primarily through deficit-oriented narratives of decline and vulnerability~\cite{vines2015age}. Such framings risk treating older adults as incapable users rather than as people navigating complex financial, social, and institutional systems. This means that older adult financial abuse is often framed as a problem of individual poor judgment rather than as an outcome shaped by banking interfaces, delegated access arrangements, notification systems, and administrative burden. Prior research across gerontology, public policy, and law has examined financial exploitation and its risk factors~\cite{wood2017financial, zhang2023elder, steinman2017risk}. Also, HCI research has increasingly examined older adults' use of digital financial technologies and reliance on others for financial activity~\cite{jin2022used, thomas2023exploring}. However, little is known about how these financial practices, along with digital systems and institutional processes, play a role in their financial abuse. In particular, there remains a gap in examining how technological, social, and institutional mechanisms enable or intensify financial abuse involving older adults.

To address this gap, we analyze CFPB complaint narratives to examine how older adult financial abuse is reported, interpreted, and resolved. CFPB complaints provide valuable first-person narratives. However, these complaints are self-reported accounts reported either by themselves or by their family members and do not constitute independently verified or legally adjudicated findings of abuse. Moreover, submission to the CFPB does not necessarily mean that a complainant explicitly used the term “financial abuse”; rather, it indicates that the complainant considered the financial conduct or its consequences sufficiently harmful, improper, unfair, or unresolved to seek institutional intervention. We therefore use the term ``reported financial abuse'' to encompass alleged exploitative conduct as well as associated institutional, technological, and administrative failures that complainants described as producing or compounding financial harm. \added{For general financial service failures, we consider both what went wrong and how the institution responded. A failed transaction or account closure alone does not constitute financial abuse. We include cases where institutions reportedly refused assistance, prolonging financial hardship and undermining older adults' control over their financial resources. For readability, we use ``financial abuse'' in this complaint-centered sense throughout this paper.}

Our study addresses the following research questions:

\textbf{RQ1:} What forms of financial abuse targeting older adults emerge from CFPB complaint narratives?

\textbf{RQ2:} How do technological, institutional, and social factors shape older adults’ experiences of financial abuse?

\textbf{RQ3:} What impacts do these forms of financial abuse have on older adults?

To answer these questions, we used an LLM-assisted curation pipeline followed by human validation and identified 3,832 relevant complaints. Given that the CFPB archive lacks structured classifications and thematic categories, this curation was a significant challenge. We then conducted qualitative analysis on a sample of 1,500 complaints to examine recurring forms of abuse, the mechanisms that shaped their experiences, and their consequences. Our analysis identified six recurring categories of reported financial abuse, spanning delegated financial authority, public benefits and entitlements, late-life needs, account-related disruptions, debt and lending exploitation, and fraud. Across these categories, institutional barriers, digital-first systems, fragile shared and delegated access, and information asymmetries often enabled, compounded, or prolonged financial abuse. These experiences extended beyond monetary loss, threatening basic needs, eroding trust, autonomy, and privacy, and imposing physical, emotional, and cognitive burdens.

Our work makes the following three contributions:

\begin{enumerate}
    \item We contribute a large-scale, human-validated dataset of 3,832 CFPB complaints involving reported financial abuse of older adults\footnote{The dataset can be accessed via the following link: \url{https://github.com/ProtikDey/older-adult-financial-abuse-dataset}.} to support future computational and human-centered research on financial safety.
    \item We provide an empirically grounded account of older adult financial abuse that extends beyond transaction-level fraud by showing how harmful financial experiences emerge through interactions among delegated relationships, digital financial systems, institutional procedures, and later-life financial needs. This account includes a complaint-based taxonomy that makes these interconnected forms of abuse visible.
    \item We translate these empirical insights into design directions for safer financial systems, including more accountable delegated access, clearer and actionable risk communication, multiple pathways to support, and lower-burden recourse processes for older adults.
\end{enumerate}

\section{Literature Review}
    \subsection{Prevalence, Forms, and Contributing Factors of Older Adult Financial Abuse}

Older adult financial abuse involves the \added{unauthorized or improper use} of the financial assets or property of adults aged 60 or older\added{, often through deception, coercion, or misuse of legitimate access}~\cite{makita2021ageing,conrad2011conceptual} and is recognized in elder justice laws~\cite{elder_justice_statutes}. \added{It is one of several forms of elder mistreatment, alongside physical, emotional, and sexual abuse and neglect~\cite{acierno2010prevalence}. In a study of adult protective services cases, \citet{jackson2012pure} found that when financial abuse occurred alongside physical abuse or neglect, the person responsible was more likely to live with the older adult and be someone the older adult regarded as a caregiver. Beyond financial abuse, older adults may encounter privacy and security risks in everyday digital services~\cite{ellefsen2022privacy}, including challenges in managing online safety when experiencing cognitive changes~\cite{mentis2019upside}. These risks can overlap with financial harm when assistance involves sharing account access or personal information~\cite{latulipe2022unofficial,barber2025beyond}. Financial abuse therefore sits within a broader set of concerns about privacy, safety, and control over everyday activities.} Global estimates suggest that 6.8\% to 12\% of older adults experience financial abuse~\cite{yon2017elder,kitaw2025elder,acierno2010prevalence}. In 2023 alone, Americans aged 60 and older reported billions of dollars in losses to the Federal Bureau of Investigation~\cite{fbi_elderfraud_2024}. However, these estimates capture only part of the problem. Many cases are never reported, especially when the person causing harm is a family member or another trusted person~\cite{burnes2017prevalence}. Underreporting limits our understanding of both the scale of the problem and the situations in which it occurs.

Older adult financial abuse includes fraud, theft, misuse of money or property, and other forms of exploitation~\cite{deliema2018elder,jackson2012pure}. It may be committed by strangers, organizations, family members, caregivers, or other trusted people~\cite{hall2023trust,zhang2023elder}. Abuse involving trusted people can be difficult to identify because they may already help with financial tasks or have access to accounts and financial information~\cite{latulipe2022unofficial,havens2024proxy}. Such support may be necessary, but it can create opportunities for misuse, \added{which can damage trust~\cite{hall2023trust}}. Financial abuse therefore spans stranger-perpetrated fraud, trusted relationships, and delegated financial arrangements.

Prior work identifies social isolation, changes in financial decision-making ability, cognitive decline, and limited financial literacy as risk factors~\cite{maryam2022broken,alarcon2019financial,santos2019ageing}. Limited digital literacy and unfamiliarity with changing financial systems can also increase exposure to fraud~\cite{zheng2024does}. However, focusing only on these factors can frame older adults as less capable financial users~\cite{vines2015age}. Risk also arises from the people, institutions, and systems around them~\cite{fraga2022elder,knight2016influences,burnes2021estimated}. Prior interventions have included financial education~\cite{deliema2018elder,zheng2024does,yu2023association}, community-based responses~\cite{naughton2016exploring}, and technological fraud-detection tools~\cite{wang2019semi}. Yet these approaches often address only one part of a broader social and institutional problem~\cite{santos2019economic}.

Financial institutions can play an important role in identifying unusual transactions, but responding to abuse can be difficult when transactions appear authorized or involve trusted representatives~\cite{latulipe2022unofficial,havens2024proxy}. Research with banking professionals shows that these cases often require staff judgment, specialized training, and coordination among banks, social services, law enforcement, and legal systems~\cite{phelan2023financial,frb2024elder}. Institutional policies also determine when financial professionals can intervene~\cite{frb2024elder,cfpb2019elder}. Laws that give financial institutions greater authority to respond have been associated with lower levels of financial exploitation, especially in areas where older adults experience greater social isolation~\cite{carlin2023deputizing}. Institutional procedures can therefore help prevent harm or make it harder to recognize and address.

Technology adds another layer to these institutional and social conditions. \added{HCI research shows that} digital banking systems can create difficulties involving passwords, error recovery, privacy, security, and trust~\cite{jin2022used, ellefsen2022privacy,mentis2019upside}. \added{Research on assisted financial management distinguishes formal authority, such as power of attorney or guardianship, from informal help with tasks such as paying a bill~\cite{latulipe2022unofficial,havens2024proxy}.} \added{But} when \added{these} platforms \added{fail to} provide formal ways to delegate financial tasks, older adults and their helpers may share passwords or account credentials~\cite{latulipe2022unofficial,barber2025beyond}. These informal practices can reduce privacy and make it difficult to determine who performed a transaction~\cite{barber2025beyond}. \added{To address this problem, \citet{havens2024proxy} studied a proxy account that gave helpers permission to carry out specific banking tasks. Participants valued having clear limits on what a helper could do.} Negative interactions with close network members have been associated with financial exploitation~\cite{liu2017role}. Perpetrator influence, competing family priorities, and poor coordination among service providers may further obstruct help-seeking~\cite{kilaberia2023terrific}. Financial abuse is therefore shaped not only by individual circumstances, but also by social relationships, technology design, and institutional responses.

Existing research establishes the prevalence and forms of older adult financial abuse and identifies important individual, social, technological, and institutional factors. \added{These factors are often studied separately or within a specific setting, such as delegated banking~\cite{latulipe2022unofficial,barber2025beyond}. Prior taxonomies classify fraud by the type of scheme~\cite{beals2015framework} or distinguish stranger fraud from exploitation by trusted others~\cite{deliema2018elder}. \citet{deng2025auntie} studied younger family members' accounts of online fraud targeting older adults in China. Their taxonomy describes the scams relatives encountered and how they helped older adults recognize and respond to them.} Less is known about how \added{these factors} intersect across real-world \added{older adult} consumer complaints or how financial systems may enable, compound, or fail to resolve harm. We address this gap by examining complaints across a broad range of financial contexts. \added{Our taxonomy brings together the problems reported by older adults and those acting on their behalf, including abuse by trusted people and difficulties accessing accounts or benefits.}

\subsection{Impacts of Financial Abuse in Later Life}

The effects of financial abuse extend beyond the initial loss of money or property. Older adults may depend on fixed incomes, savings, pensions, benefits, or other assets intended to support their long-term needs~\cite{james2014correlates}. As a result, even a modest loss can make it harder to pay for housing, food, medicine, transportation, and care~\cite{burnes2017prevalence,lichtenberg2016financial,jackson2012pure}. Recovery may be especially difficult when an older adult has few ways to replace lost income or savings~\cite{wood2017financial,hall2022financial}.

Financial abuse can also affect physical and mental well-being. Prior studies associate financial exploitation with depression, anxiety, reduced confidence, and loss of trust~\cite{dong2015elder,dong2013elder,patel2018prevalence,folorunsho2025impact,yang2025psychological}. Lower confidence in financial decision-making may also increase vulnerability to later exploitation~\cite{spreng2016cognitive}. Research further links elder mistreatment and financial exploitation with greater use of health services, including hospitalization~\cite{dong2013elderhospital,dong2013association}. Financial loss and the work required to address it can therefore compound existing health, social, and financial challenges.

Harm may be particularly severe when the person responsible is a family member, caregiver, or another trusted person. In such cases, older adults experience both financial loss and betrayal. Family financial exploitation has been associated with greater stress, financial difficulty, and, in some cases, larger losses than exploitation by strangers~\cite{hall2023trust}. Older adults may also experience shame, fear, anger, or self-blame~\cite{nguyen2021perceived}. Dependence on the person involved for care, housing, transportation, or other support may discourage reporting and make it harder to seek help~\cite{kilaberia2022successful}.

The effects can continue long after the initial event. The CFPB describes recovery as a process of recognizing the abuse, reporting it, supporting an investigation, and attempting to recover lost funds~\cite{CFPB2022Recovery}. Barriers may arise at every stage. Older adults may be unsure whether a transaction was abusive, reluctant to report someone they trust, or unable to provide the documentation required to support a complaint~\cite{deliema2018elder,hall2023trust,ABA2023}. Even when abuse is reported, institutions may not stop the harm or recover the money. These challenges show that the impact of financial abuse depends not only on the initial loss, but also on whether people can obtain timely and effective recourse.

\subsection{\added{Prevalence and Impact of Financial Abuse Among At-Risk Groups}}
\added{Financial abuse is a form of exploitation that affects many at-risk populations~\cite{acierno2010prevalence}. Individuals with visual impairments, cognitive disabilities, racial and ethnic minority status, LGBTQ+ status, or mental health conditions face disproportionate financial risk due to intersecting structural, social, and economic factors~\cite{beach2010financial,dammeyer2018national,olofsson2015higher}. In their analysis of CFPB complaints, \citet{bhattacharya2024shortchanged} found that some intimate partner financial abuse survivors struggled to obtain the records their financial institutions required to investigate disputed transactions. %In one complaint, a survivor reported that the institution relied on earlier payments between the partners to dismiss a later dispute. 
The at-risk populations also have to depend more on caregivers, have less access to accessible financial services, and face systemic discrimination, all of which increase the risk of manipulation, fraud, and coercive financial control~\cite{gutman2024characteristics,brunes2021serious}.}

\added{People with visual impairments face an elevated risk of financial and other abuse~\cite{olofsson2015higher}, and one survey found that they reported financial violence more often than people with other physical disabilities~\cite{dammeyer2018national}. In a study of ride-hailing payments in India, a rider with a visual impairment described having to trust the driver to return the correct change~\cite{kameswaran2019cash}.}

\added{Older African American adults are disproportionately affected by financial abuse compared to white peers. One population-based U.S. survey found that 23.0\% of African American respondents reported financial exploitation since age 60, compared with 8.4\% of non-African American respondents~\cite{beach2010financial}. Research with older LGBTQ+ adults also documents how family relationships and concerns about discrimination can shape experiences of abuse~\cite{marchbank2024we,gutman2024characteristics}. Older lesbian and bisexual women who reported financial abuse frequently identified siblings or other relatives as the people responsible~\cite{gutman2024characteristics}. In these cases, perpetrators may exploit systemic discrimination or gaps in institutional protection~\cite{marchbank2024we}.}

\added{Individuals experiencing cognitive impairment, including dementia, also face a higher risk of financial abuse, particularly when they rely on someone else for help with financial decisions~\cite{lichtenberg2016financial,dong2011association}. Family members, caregivers, and service providers may misuse this access, leading to loss of assets and autonomy~\cite{lichtenberg2016financial}. Studies also link financial abuse to depression, anxiety, and poorer self-rated health~\cite{lavery2020mental,yang2025psychological}. As in the studies of intimate partner abuse and assisted banking, an important question is what the person agreed to when they accepted help. In later life, challenging misuse may be especially difficult when the same person also provides daily care~\cite{kilaberia2022successful}.}

\section{Methodology}
    We utilized a mixed-methods design, integrating LLM-based classification for large-scale data curation with human-centered thematic analysis. The rationale behind this dual-method design is to leverage the scalability of LLM\added{s} while retaining the interpretive power of human qualitative coding.

\subsection{CFPB Dataset Overview}
The Consumer Financial Protection Bureau (CFPB) maintains a large-scale repository~\cite{cfpb2023} of consumer complaints, where users \added{submit complaints related to financial products and services}. Each complaint includes 18 data fields, such as company, issue, product, complaint date, consumer complaint narrative, etc. Among these fields, the ``Consumer complaint narrative" (CCN) contains the complaints as free-form text. The CFPB also redacts sensitive information such as names, addresses, disabilities, etc\added{.,} from the narratives to protect the consumers' privacy while preserving narrative structure necessary for qualitative analysis.

The CFPB complaint database is publicly available and widely used in prior research on consumer financial harm~\cite{bhattacharya2024shortchanged}. While the dataset is self-reported and therefore subject to reporting bias, it provides one of the largest repositories of first-person financial abuse narratives. % The redaction of personally identifiable information by CFPB reduces privacy risks while preserving narrative structure necessary for qualitative analysis. 
Because complaints are voluntarily submitted, our analysis reflects reported experiences rather than the full prevalence of elder financial abuse.

\subsection{Data Curation and Classification Pipeline}
\begin{figure*}[ht]
\centering
\includegraphics[width=\textwidth, height=\textwidth]{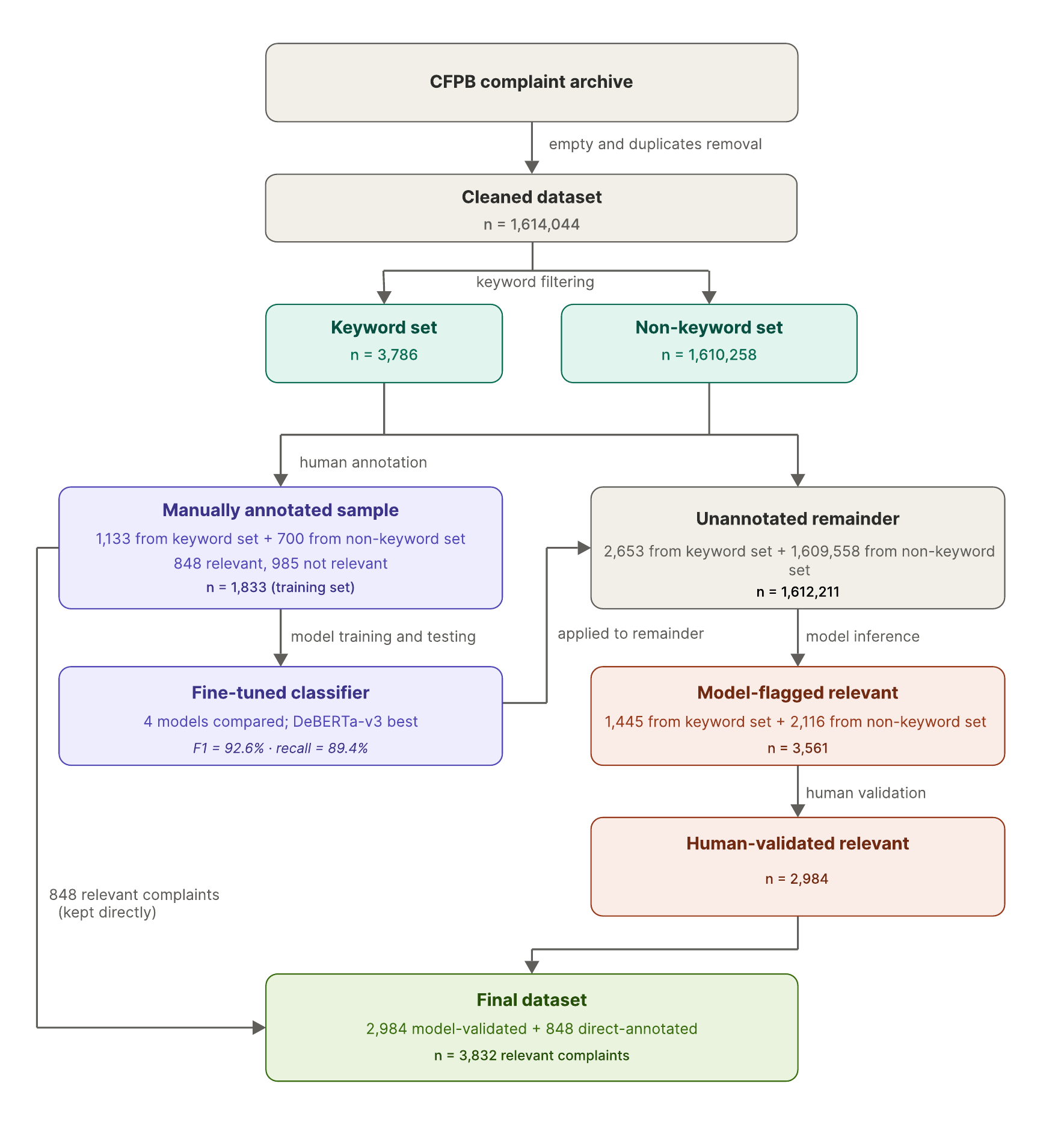}
\caption{Human-in-the-loop data curation and classification pipeline. Beginning from the full CFPB complaint archive, empty and duplicate narratives were removed (1,614,044 remaining) and partitioned by keyword filtering into a keyword set (3,786) and a non-keyword set (1,610,258). From both sets, stratified sample\added{s} were drawn for human annotation (1,833 complaints; 848 relevant, 985 not relevant), which served as the training and testing set for a fine-tuned classifier. The trained classifier (DeBERTa-v3-large) was applied to the remaining 1,612,211 unannotated complaints, flagging 3,561 as relevant, of which human validation confirmed 2,984. Combined with the 848 directly annotated relevant complaints, this produced a final dataset of 3,832 older adult financial abuse complaints.}
\label{fig:data_pipeline}
\Description{A top-to-bottom flowchart starts with the CFPB complaint archive. After empty and duplicate narratives are removed, keyword filtering divides the complaints into two sets. Both sets feed into two branches. On the left, researchers label a sample of 1,833 complaints, which is used to train and evaluate the classifiers. On the right, the selected classifier, DeBERTa-v3-large, screens the unannotated remainder. Researchers review the 3,561 complaints flagged by the model and retain 2,984. At the bottom, these 2,984 complaints join the 848 relevant complaints from the manually labeled sample to form the final dataset of 3,832 complaints.}
\end{figure*}

We developed a hybrid human-in-the-loop pipeline to curate a high-quality dataset of elder financial abuse complaints from the CFPB database. Our approach combines keyword-based filtering, expert annotation, and fine-tuned large language models, ensuring both scalability and interpretability in a domain where contextual sensitivity is essential (Figure \ref{fig:data_pipeline}).

\subsubsection{Data Collection and Initial Preprocessing} We downloaded the whole CFPB complaint archive. To ensure data quality and textual validity, we applied two initial preprocessing steps: 1)~\emph{Empty Narrative Removal}: complaints with empty or null CCN were excluded; 2)~\emph{Duplicate Removal}: by employing similarity checks, we removed duplicate complaints. Applying these two filters yielded 1,614,044 unique and valid complaints for further processing.

\subsubsection{Keyword-Based Filtering} Since older adult financial abuse is a low-prevalence class in open complaint corpora, we applied keyword-based filtering to identify an enriched candidate set for annotation. \added{We applied the filtering only to the open-ended Consumer Complaint Narrative (CCN) field as it contains the whole complaint narrative.} Our keywords, manually curated through prior literature~\cite{james2023co,shang2024knowledge,schroeder2023older,kolade2022strategies} and pilot analysis, included lexical variants (e.g., plural forms, simple misspellings) such as `elderly,' `senior citizen,' `older adult,' `old age,' `ageing,' and `older people'. This keyword search yielded 3,786 complaints, referred to as the \emph{keyword} set, which were likely to include references to elder abuse. The remaining complaints are referred to as the \emph{non-keyword} set.

\subsubsection{Manual Annotation and Coding Protocol} From both the keyword and non-keyword subsets, we selected samples for manual annotation. We labeled the complaints using the following binary schema: 1)~Relevant: The narrative contains sufficient evidence that the complaint involves an older adult and describes a financial experience perceived by the complainant as harmful, improper, unfair, exploitative, or unresolved; 2)~Not Relevant: The narrative does not contain sufficient evidence of older-adult involvement, does not describe a financial harm involving the older adult, or provides insufficient contextual information. \added{For general service failures, relevance also required that the institution reportedly refused assistance. We developed these relevance criteria from prior work~\cite{deliema2018elder,phelan2023financial} and preliminary narrative reading.}

%We sampled 1,133 complaints from the keyword set and 700 from the non-keyword set. The first two authors independently reviewed and annotated complaints and met weekly to resolve the differences in their annotating. We created an initial dataset of 848 relevant and 985 not relevant complaints. This dataset served as the training set for our classification model.

\added{We iteratively annotated complaints, fine-tuned models, and evaluated performance, initially sampling batches of 100–200 complaints from both keyword and non-keyword sets. The first two authors independently labeled each complaint using the relevance criteria mentioned above. They met weekly to discuss the disagreements and determined the final labels. One significant type of case that was discussed involved narratives in which complainants expressed concern that their reported complaint could also affect others, particularly older adults. As there was no clear indication that an older adult was abused, we labeled this type of complaint as not relevant.}

\added{After labeling 800 total complaints, we began iteratively fine-tuning and evaluating the classification models, adding samples from both keyword and non-keyword sets to the training dataset. 
%we started fine-tuning the classification models and evaluated the performance using these labeled complaints as the training dataset. We iteratively sampled and labeled more complaints from the keyword and non-keyword sets and added them to the training dataset to improve the performance. We kept evaluating the performance of the models in each iteration of the labeling and training process. 
The authors continued to meet weekly to discuss any labeling disagreements and calculated the inter-rater reliability during these rounds (Cohen’s kappa between 0.74 and 0.82). The models' performance saturated at 1,250 total complaints in the training dataset, and further labeling yielded no improvement. We continued labeling to ensure saturation and stopped at 1,833 total complaints (1,133 keyword and 700 non-keyword), including 848 relevant and 985 irrelevant complaints. %as additional data no longer improved performance. This resulting training dataset of 1,833 total complaints contained 1,133 complaints from the keyword set and 700 from the non-keyword set. Of these, 848 were relevant and 985 were not relevant.
}

\subsubsection{Large Language Model Training} \added{We initially explored zero-shot and few-shot classification. Neither classification approach performed consistently well across all evaluation metrics. We therefore adopted a supervised fine-tuning approach to learn the relevance criteria from manually annotated narratives.}

We fine\added{-}tuned multiple pretrained large language models: RoBERTa-large~\cite{liu2019roberta}, BART-large~\cite{lewis2019bart}, GPT2-medium~\cite{radford2019language}, and DeBERTa-v3-large~\cite{he2021debertav3} on the annotated dataset using the Simple Transformers framework~\cite{rajapakse2024simple}. Each model was trained with the following strategy:

\begin{itemize}
    \item Input Text: Full CCN as input
    \item Preprocessing: To prepare the text for model training, we removed all HTML tags, hyperlinks, and non-alphabetic characters.
    \item Cross-Validation: To ensure robustness, class balance, and reduce sampling bias\added{,} we used stratified 10-fold cross-validation~\cite{pranto2022you}.
    \item Evaluation Metrics: Accuracy, precision, recall, and F1-score were calculated per fold using scikit-learn~\cite{pedregosa2011scikit} functions.
\end{itemize}

We selected these four models to cover a range of strong transformer architectures commonly used for text classification. RoBERTa-large and DeBERTa-v3-large provide state-of-the-art bidirectional encoders optimized for nuanced sentence-level judgments, while BART-large adds a sequence-to-sequence model that can better capture long, structured narratives. GPT2-medium offers a baseline with different inductive biases, allowing us to test whether pretraining helps on this task. This comparative setup allows evaluation across architectural paradigms while prioritizing generalization performance.

The DeBERTa-v3-large model consistently outperformed other variants with 93.4\% mean accuracy, 96.2\% mean precision, 92.6\% mean F1-score, and 89.4\% mean recall (Table \ref{tab:model_performance}). %This model was selected due to its enhanced attention mechanisms and strong capability to interpret complex, context-rich narratives, an essential requirement for detecting nuanced indicators of elder financial abuse. 
%To ensure robustness and generalization across varying class distributions, we employed stratified 10-fold cross-validation, which also mitigates overfitting and sampling bias~\cite{pranto2022you}.

\begin{table*}[ht]
\caption{\added{Model performance (best model in \textcolor{red}{red}). All metrics are calculated on the evaluation set using annotator labels as the reference. Accuracy is the percentage of complaints correctly classified as relevant or not relevant. Precision is the percentage of complaints predicted as relevant that annotators also labeled relevant. Recall is the percentage of annotator-labeled relevant complaints that the model correctly identified as relevant. F1 combines precision and recall using their harmonic mean.}}
\label{tab:model_performance}
\centering
\begin{tabular}{|l|c|c|c|c|}
\hline
\textbf{Model} & \textbf{Accuracy (\%)} & \textbf{Precision} (\%) & \textbf{Recall} (\%) & \textbf{F1-score} (\%) \\
\hline
\textcolor{red}{deBERTa-v3-large} & \textcolor{red}{93.4} & \textcolor{red}{96.2} & \textcolor{red}{89.4} & \textcolor{red}{92.6} \\
\hline
roBERTA-large        & 89.8 & 92 & 83.8 & 87.6 \\
\hline
bart-large       & 90 & 89.4 & 87.4 & 88.2 \\
\hline
gpt2-medium     & 80.6 & 80 & 80.4 & 79.6 \\
\hline
\end{tabular}
\Description{Comparison of four text-classification models using accuracy, precision, recall, and F1 score. \added{All metrics are calculated on the evaluation set using annotator labels as the reference. Accuracy is the percentage of complaints correctly classified as relevant or not relevant. Precision is the percentage of complaints predicted as relevant that annotators also labeled relevant. Recall is the percentage of annotator-labeled relevant complaints that the model correctly identified as relevant. F1 combines precision and recall using their harmonic mean. DeBERTa-v3-large performs best across all metrics, with 93.4\% accuracy, 96.2\% precision, 89.4\% recall, and 92.6\% F1 score. RoBERTa-large achieves 89.8\% accuracy, 92.0\% precision, 83.8\% recall, and 87.6\% F1; BART-large achieves 90.0\%, 89.4\%, 87.4\%, and 88.2\%, respectively; and GPT2-medium achieves 80.6\%, 80.0\%, 80.4\%, and 79.6\%, respectively.}}
\end{table*}

\subsubsection{Final Dataset Curation Via Model Inference and Human Validation} 
We expanded the dataset by applying the trained model for inference and then using human validation to ensure that only high-confidence relevant complaints were retained. We applied the trained DeBERTa-v3-large model \added{to} the remaining keyword (2,653) and non-keyword (1,609,558) set\added{s} of complaints that were not annotated manually. The inference yielded 1,445 relevant complaints from the keyword set and 2,116 from the non-keyword set. Prior research has demonstrated that LLMs may rely on superficial lexical cues rather than contextual reasoning~\cite{gururangan2018annotation}. To address this, the first two authors manually reviewed the two sets of inferred ``relevant'' complaints and resolved conflicts through discussion. \added{As in the initial annotation stage, disagreements concerned whether narratives provided sufficient evidence of older-adult involvement and met our relevance criteria. The first two authors resolved these disagreements through discussion, with occasional involvement from the last author.} This process reduced the risk that the model merely learned keyword presence rather than contextual references. After the review, 1,350 complaints from the keyword set and 1,634 complaints from the non-keyword set were finalized as relevant. This process filtered out false positives, ensuring high precision in the final dataset. \added{To assess potential false negatives, we randomly sampled and manually reviewed 300 non-keyword and 100 keyword complaints classified as not relevant, but none met our relevance criteria.}
This inference procedure enabled us to curate a final dataset of 3,832 high-confidence older adult financial abuse complaints~\footnote{\url{https://github.com/ProtikDey/older-adult-financial-abuse-dataset}}.

%We used pretrained transformer language models only to support large-scale corpus curation. Their role was limited to identifying candidate complaints that potentially involved reported financial abuse or associated financial harm concerning older adults. The models did not generate qualitative codes, construct the taxonomy, interpret complaint narratives, or produce the findings and design recommendations. All model-flagged complaints included in the final corpus were reviewed by human annotators, and the subsequent qualitative analysis was conducted entirely by the researchers.
We used the pretrained language models only to identify candidate complaints for corpus curation. They did not generate qualitative codes, construct the taxonomy, interpret narratives, or produce the findings and design recommendations. Human annotators reviewed all model-flagged complaints in the final corpus, and the researchers conducted all qualitative analysis.

\subsection{Qualitative Analysis}
To gain in-depth insight into older adults’ experiences of financial abuse, we conducted a qualitative thematic analysis of a subset of the curated complaints. Because reading and coding all 3,832 narratives in depth is resource-intensive, we adopted a sampling strategy aimed at balancing breadth and depth while monitoring thematic saturation.

\subsubsection{Sampling Strategy}
We randomly selected 1,500 complaints from the 3,832 relevant cases for qualitative analysis. To avoid overrepresenting any single category of financial product or abuse type, we stratified the sample by CFPB product category (e.g., mortgage, credit card) and by model origin (keyword vs. non-keyword), proportional to their distribution in the curated dataset. This ensured coverage of different financial contexts and narrative styles.

\subsubsection{Coding Approach}
\label{sec:coding_approach}
We used a hybrid deductive–inductive approach~\cite{thomas2006general,macqueen1998codebook,braun2006using}. First, drawing on prior literature on elder financial abuse~\cite{phelan2023financial,deliema2018elder} and preliminary readings of the data, the first two authors collaboratively defined a small set of high-level sensitizing concepts\added{: types of abuse, contributing factors, consequences, and who reported the complaint}. These concepts served as starting points rather than fixed categories.

We then conducted open coding~\cite{neale2016iterative,saldana2021coding} within these broad areas. In the initial round, both authors independently coded the same 100 complaints to generate candidate codes describing specific abusive situations, institutional dynamics, and impacts. The authors met to compare codes, merge overlapping ones, and refine definitions. These discussions produced a preliminary codebook with code names, descriptions, and illustrative examples. \added{One of the major discussions we had in these meetings was about how to choose a primary code when a complaint described more than one type of abuse. In cases where abuses overlapped, we considered how the problem began and which harm had the greatest consequences for the older adult. For example, after a person with power of attorney requested a cashier’s check for an older adult, the bank froze her account. Since the main reported harm was the loss of access to savings, we categorized this complaint under bank account freeze and closure. Because we assigned each complaint one primary abuse type, our taxonomy captures the principal reported harm but does not quantify the co-occurrence of different abuse types.}

In the second round, both authors independently coded an additional 200 complaints using the evolving codebook, further clarifying ambiguous codes, adding new ones where necessary, and merging rarely used or redundant codes. In total, 300 complaints (20\% of the 1,500) were double-coded during codebook development. We computed inter-rater reliability on this subset (Cohen’s kappa of 0.86); disagreements were again resolved through discussion.

Given the high inter-rater reliability, we divided the remaining 1,200 complaints between the two authors for individual coding in weekly batches of approximately 200 complaints. Weekly meetings were used to discuss edge cases, update definitions for emergent patterns, and ensure consistency.

%Complaints could receive multiple codes, reflecting the fact that a single narrative often described several abuse mechanisms and impacts.

We monitored thematic saturation throughout coding by tracking the introduction of new codes in each batch. \added{We also looked for patterns across the types of abuse, factors, impacts, etc. As these patterns emerged, we began grouping related codes. These groupings helped us develop the taxonomy of reported abuse and identify recurring factors and impacts. For example, \emph{Power of Attorney} and \emph{Legal Guardianship} both involved another person exercising authority over an older adult's finances. We grouped them under \emph{Delegated Financial Authority} and kept them as distinct types because that authority came from different arrangements. We used these shared patterns to group related types of harm into the broader categories in the taxonomy}. After approximately 1,300 complaints, very few new substantive codes were introduced, and those that appeared were minor variations of existing ones. By 1,500 complaints, we observed that no substantially new patterns were emerging, and we judged thematic saturation to have been reached for our research questions. We thus limited detailed coding to the selected 1,500 complaints. The final codebook is provided in the supplementary material to support transparency and reproducibility.

\subsection{\added{Ethical Considerations}}
\added{The CFPB's strategic plan identifies consumer complaints as a resource for detecting consumer risks and includes protecting consumers from abusive practices among its objectives~\cite{cfpb2026strategic}. Our study aligns with these objectives by examining older adult financial abuse and identifying opportunities for safer financial systems. Releasing the curated dataset can extend this public benefit by enabling further research on financial safety and protection for older adults. We include complaint excerpts to substantiate our interpretations and release the curated narratives to support examination and reuse of our analysis. In both the paper and dataset, we preserve CFPB redactions and do not attempt to identify complainants or link their narratives to external personal information.}

\section{Findings}
    In this section, we present our findings aligned with the three guiding research questions. We begin by examining the forms of financial abuse reported in CFPB complaint narratives and organizing them into a structured taxonomy (RQ1). Second, we examine the social, institutional, and technological conditions that enabled these \added{forms of} abuse or made them more difficult to resolve (RQ2). Third, we describe their financial, practical, and emotional consequences, including the burdens older adults encountered while seeking recourse (RQ3).

\subsection{Taxonomy of Older Adult Financial Abuse (RQ1)}
To systematically capture the diverse \added{forms of} financial abuse of older adults, we identified low-level abuse types from the complaint narratives. As defined in Section~\ref{sec:into}, we use ``financial abuse” as shorthand for complainant-reported financial abuse and associated harms and \added{failures}. %The types therefore represent how complainants described harmful or improper financial experiences, not independently verified determinations of wrongdoing.
\added{For example, some complaints mention abuse directly, such as fraud, coercive debt collection, etc. Others described general financial service failures, such as failed transactions. We include these cases in our taxonomy when complainants described how institutional refusal to provide assistance added to their financial difficulty. Our focus is therefore not the service failure alone, but the subsequent institutional response that complainants experienced as abusive.}

\begin{figure*}[h]
\centering
\includegraphics[width=0.6\textwidth]{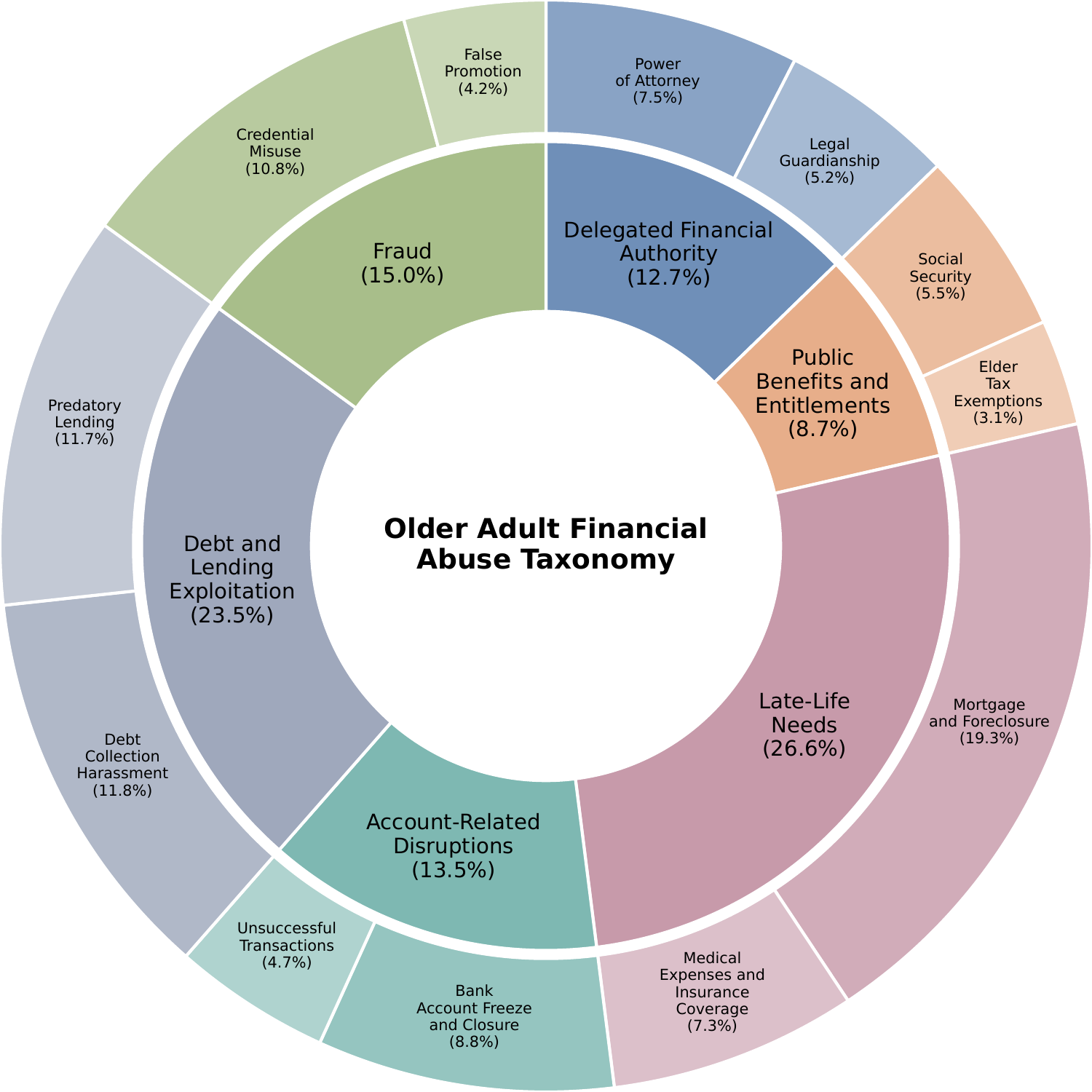}
\caption{Hierarchical organization of financial harms reported across the 1,500 qualitatively coded complaints. Categories reflect complainants’ accounts and should not be interpreted as independently verified abuse, legal wrongdoing, or population prevalence. The inner ring presents the six high-level categories, and the outer ring presents their low-level types. Percentages describe the coded sample.}
\label{fig:pie_chart}
\Description{A two-ring donut chart presents the taxonomy of financial harms reported in 1,500 qualitatively coded complaints. The inner ring contains six high-level categories: Late-Life Needs, 26.6 percent; Debt and Lending Exploitation, 23.5 percent; Fraud, 15.0 percent; Account-Related Disruptions, 13.5 percent; Delegated Financial Authority, 12.7 percent; and Public Benefits and Entitlements, 8.7 percent. The outer ring divides each category into its low-level types: mortgage and foreclosure, and medical expenses and insurance coverage; debt collection harassment and predatory lending; credential misuse and false promotion; bank account freeze and closure, and unsuccessful transactions; power of attorney and legal guardianship; and Social Security and elder tax exemptions, respectively. Late-Life Needs is the largest high-level category, and Public Benefits and Entitlements is the smallest. Appendix A provides definitions, counts, and percentages for every category and low-level type.}
\end{figure*}

Following prior work that used an empirically grounded taxonomy to make population-specific risks more visible and actionable, we organize the reported experiences into defined categories and low-level abuse types~\cite{yu2025youth}. These low-level types represent concrete, specific abusive situations described by complainants. Complaints could describe multiple harmful experiences; however, for this taxonomy, we assigned each complaint one primary low-level type and corresponding high-level category. After identifying the low-level abuses, we grouped them into six categories based on shared abuse mechanisms and products: \textit{\textbf{Late-Life Needs (26.6\%), Debt and Lending Exploitation (23.5\%), Fraud (15\%), Account-Related Disruptions (13.5\%), Delegated Financial Authority (12.7\%), and Public Benefits and Entitlements (8.7\%)}}. Percentages refer to the share of coded complaints in our 1,500-complaint qualitative sample. Figure \ref{fig:pie_chart} presents the taxonomy overview of these abuse categories and their corresponding low-level types through a hierarchical pie chart. Table~\ref{tab:abuse_taxonomy} in Appendix~\ref{app:taxonomy} provides the definitions, counts, and percentages for all high- and low-level abuse types.

While several of these categories reflect financial abuse mechanisms that are commonly discussed in financial security research, others emerge from circumstances closely tied to later life. In particular, \textit{\textbf{Delegated Financial Authority, Public Benefits and Entitlements, and Late-Life Needs}} capture abuse situations that arise from caregiving arrangements, reliance on government benefits, and financial decisions of older adults. These abuse types have less presence in existing HCI work, despite being central to the financial experiences of older adults, underscoring the need for focused investigation. In contrast, the other abuse types have been examined in HCI and financial security research~\cite{sec_combating, nguyen2021perceived}, but rarely through the lens of how they uniquely intersect with older adults’ specific financial lives. In the remainder of this subsection, we detail each abuse category and illustrate how these abuses manifest in real-world complaint narratives.

\subsubsection{Delegated Financial Authority}
This category \added{(n=191)} involves cases in which financial decision-making authority is transferred to another person or institution. Mechanisms such as power of attorney or guardianship are intended to help older adults manage their finances when assistance is needed. However, these arrangements can also create opportunities for abuse when authority is misused or when institutions fail to verify or manage delegated access properly.

\textbf{Power of Attorney (POA).} Complaints involving POA \added{(n=113)} expose both institutional friction and opportunities for exploitation. In some complaints, family members tried to use POA to manage accounts for deceased parents or grandparents to settle debts, close loans, or cover final expenses. Yet even when legal documentation was provided, institutions often refused to proceed, demanded extra forms, or required repeated submission of the same documents. At the same time, other complaints revealed the opposite risk: institutions accepted questionable POA documentation and allowed unauthorized individuals to access older adults’ funds. In one case, an individual presented a POA allegedly signed by their godmother and the bank allowed that person to drain her bank account:

\begin{quote}
    \textit{``My XXXX-year old godmother opened a joint account with me for the purpose of saving money for her funeral. In the summer, an individual presented the bank with a Power of Attorney purportedly signed by my godmother. In fact, the PoA was never notarized by the signature purporting to be hers.''}
\end{quote}

\textbf{Legal Guardianship.} Complaint narratives show that legal guardianship \added{(n=78)} can become a source of abuse when financial institutions fail to recognize court-approved authority in a timely manner. Unlike POA abuse, which more often involved the finances of deceased older adults, guardianship abuse was more closely tied to the ongoing care of living older adults who could no longer manage finances independently. In principle, guardianship is intended to protect them by allowing a court-approved guardian to access funds for housing, medical care, and daily needs. However, even when guardians had valid court documents, institutions could delay or ignore that authority, leaving essential funds inaccessible. One complaint described a court-ordered guardianship that was not honored:

\begin{quote}
    \textit{``The reason is because Merrill Lynch has not honored the guardianship documents and therefore the guardian has not been able to access funds which are necessary to pay for the ward 's care. The elderly ward is now facing eviction from her care facility due to non-payment.''}
\end{quote}

\subsubsection{Public Benefits and Entitlements}
Older adults often rely on government-administered benefits and age-based financial protections to maintain financial stability after retirement. Our analysis identifies abuse arising when institutions responsible for administering these benefits fail to properly process, recognize, or safeguard entitlements intended for seniors \added{(n=130)}.

\textbf{Social Security.} Our analysis reveals how older adults’ reliance on Social Security benefits creates an opportunity for abuse when financial institutions, debt collectors, or administrative systems interfere with these payments \added{(n=83)}. Because Social Security often represents the primary or sole source of income for them, any disruption can immediately threaten their financial stability. Several complaints described how institutions attempted to recover debts or enforce loan defaults by targeting Social Security payments. \added{One complaint described a threatened offset against Social Security income and difficulty obtaining assistance to prevent it:}
\begin{quote}
    \textit{``I received a letter stating my loan is in default and my Social Security funds will be offset... They said they could not stop my Social Security checks from being taken. I’m a XXXX yr. old senior with an XXXX yr. old ill mother. We’ll be homeless if they confiscate my funds.''}
\end{quote}
Another contributing factor is the interdependence between Social Security benefits and other financial infrastructures, such as \deleted{credit reporting systems, identity verification processes, and loan servicing platforms} \added{bank accounts, payment-delivery services, and loan servicing platforms}. \added{Complaints described how problems within these services affected access to deposited benefits.} \deleted{Errors or manipulation within these systems can directly disrupt access to benefits.}  \deleted{For example, one complainant reported that changes to their employment history in a credit reporting database prevented them from accessing their Social Security benefits:} \textit{\deleted{``...I was laid off of my job of twenty two years. I am now unable to receive my Social Security because Experian have allowed my history of all my employers to be deleted.''}}  \deleted{These cases illustrate how interconnected financial databases can expose older adults’ Social Security income to risks of garnishment, administrative denial, or exploitation.} \added{For example, one complainant reported that an allegedly fraudulent check had created a negative bank-account balance, against which their subsequent Social Security deposit was applied:}

\begin{quote}
    \textit{\added{``This fake check was returned to my Wells Fargo account so when my real Social Security check for \{\$1200.00\} came in it was taken to cover part of the fraudulent check and left my account in the negative.''}}
\end{quote}

\added{The complainant also reported subsequently visiting the Social Security office and arranging to receive paper checks instead. This account illustrates how a reported problem within a bank account affected access to Social Security income and prompted a change in benefit-delivery arrangements.}

\textbf{Elder Tax Exemptions.} Another recurring abuse arises from institutional failures to recognize or correctly apply senior tax exemptions and age-based financial relief programs \added{(n=47)}. Many governments provide tax reductions or exemptions for older adults, such as property tax relief, income tax deductions, or other senior-specific benefits to reduce financial burdens. However, complaint narratives reveal that these protections can become ineffective when financial institutions or administrative systems fail to properly incorporate exemption records into their calculations. As a result, older adults may be charged higher tax obligations or payments that do not reflect their legally granted exemptions. One complainant mentioned:
\begin{quote}
    \textit{``My disagreement with the taxes is based on the fact that I have sent Rocket proof that I have Senior CItizen ’s Tax Exemptions. My issue primarily is with Rocket ’s projected taxes totaling \$5000.00. They are ignoring my exemptions.''}
\end{quote}

\subsubsection{Late-Life Needs}
\leavevmode\deleted{Financial abuse in this category occurs when financial products tied to essential late-life needs such as housing or healthcare create hardships for older adults.} \added{This category (n=399) captures reported financial abuse and associated institutional failures involving financial products tied to essential later-life needs, such as housing and healthcare.} These financial arrangements often involve long-term contracts, complex repayment structures, and coordination between multiple institutions. Because housing stability and medical care are critical to their well-being, disruptions in these systems can have severe financial and personal consequences.

\textbf{Mortgage and Foreclosure.} Mortgage-related disputes were among the most common issues reported in the complaint narratives \added{(n=289)}. \deleted{While mortgage servicing disputes and foreclosure threats occur across all age groups, they}\added{These disputes} can be particularly destabilizing for older adults in later life, where housing often represents both their primary asset and a critical source of long-term stability. Complaint narratives frequently described situations where foreclosure warnings, aggressive collection calls, or repayment demands were issued even when borrowers were attempting to make payments or resolve disputes. %In some cases, complainants perceived these threats as institutional pressure tactics used to push them into accepting unfavorable repayment plans or to accelerate settlement. 
One complainant described receiving repeated foreclosure threats:

\begin{quote}
    \textit{``They keep CALLING ME AND SENDING THREATEN LETTER THAT THEY WILL TAKE MY HOUSE. I’m a senior, and my health is not good. They’re TRYING to FORECLOSURE ON ME. I DID try to pay them but everything went upside, I did make a few payment.''}
\end{quote}

\textbf{Medical Expenses and Insurance Coverage.} \deleted{Problems with medical insurance and reimbursement can affect people of any age, but they often have greater consequences for older adults, who are more likely to rely on frequent medical care, specialist visits, medications, and insurance based coverage in later life.}\added{Problems with medical insurance and reimbursement (n=110) can have serious consequences for older adults who rely on frequent medical care, specialist visits, medications, and insurance-based coverage.} Complaint narratives showed that many older adults believed certain procedures, treatments, or expenses would be covered, only to later face unexpected out-of-pocket costs, denied claims, or collection efforts. A key factor behind these harms is the complexity of medical billing and reimbursement systems, which often require patients to navigate multiple providers, submit documentation, and coordinate with insurers under strict procedures. One complainant described struggling to obtain the documentation necessary for reimbursement while already facing collection efforts: 

\begin{quote}
    \textit{``A collection agency is trying to collect an alleged debt I owe...that I need to be reimbursed for the medical expense. I am 80 years of age and I am having difficulty getting the proof I need. I have written my healthcare providers and have not heard from them either.''}
\end{quote}

%These complaints show how gaps in insurance coverage, reimbursement delays, and fragmented communication between providers and insurers can place older adults under serious financial strain, especially in later life when healthcare needs are more frequent and less optional.

\subsubsection{Account-Related Disruptions}
This category \added{(n=202)} includes cases in which older adults lose access to their accounts or cannot complete routine financial activities. Account restrictions, transaction failures, and payment disruptions have been studied in banking, fraud prevention, and financial security research, but they are usually framed as technical, operational, or service-related failures. In HCI, these issues have rarely been examined from the perspective of older adults, whose finances often depend on fixed incomes, benefit deposits, and a small number of primary accounts. %The complaint narratives show that these disruptions were not simply isolated technical problems. They often resulted from institutional decisions, verification failures, or poorly explained restrictions that blocked them from accessing or moving their money when needed.

\textbf{Bank Account Freeze and Closure.} A recurring form of abuse involved the sudden freezing, restriction, or closure of bank accounts \added{(n=132)}. Older adults described situations where accounts were locked or suspended without clear notice, adequate explanation, or timely resolution, leaving them unable to access essential funds. In one case, an older adult reported: \textit{``I got an email stating my account has been frozen. No one will tell me anything and I’m being treated as a criminal.''} \deleted{While such actions are often framed by institutions as fraud prevention or risk management measures, complaint narratives indicate that the impact on older adults was often much more severe because many depended on a single primary checking or savings account to cover their daily needs.}\added{While such actions may serve fraud prevention or risk management purposes, complaint narratives describe severe financial consequences for older adults who depended on a single primary checking or savings account to cover their daily needs.} In several cases, \added{complainants described difficulties obtaining clear explanations for account restrictions or assistance in restoring access to their money}. \deleted{institutions appeared to prioritize procedural control over accessible communication, treating complainants as suspicious rather than helping them restore access to their money.}  \deleted{These complaints suggest that routine account security practices, though general in application, can disproportionately disrupt their everyday financial stability when implemented without transparency, flexibility, or human-centered support.}\added{These complaints suggest that routine account security practices can disrupt older adults' everyday financial stability when implemented without transparency, flexibility, or adequate support.}

\textbf{Unsuccessful Transactions.}\deleted{Problems with failed transfers and unsuccessful transactions are often shaped by a combination of automated transaction systems, weak verification practices, and rigid authentication requirements.} \added{Complaints about failed transfers and unsuccessful transactions (n=70) described difficulties with automated transaction systems, verification practices, and authentication requirements.} When a transfer fails, funds are misdirected, or a withdrawal is recorded without cash being dispensed, the loss may not be temporary for older adults; it can immediately affect their financial ability. \added{Although these are general financial service failures, complainants described how the financial institutions refused to provide assistance in recovering the missing funds. %, which they experienced as abusive.
} In one complaint, an older adult attempted to withdraw cash from an ATM, but the machine did not dispense any money even though the bank later treated the transaction as successful \added{and refused to provide resolution}:

\begin{quote}
    \textit{``They’ve deducted the money from my account and as an XXXX yr old widow, I can’t afford to lose that type of money when nothing that happened was my fault. I may be old but I’m not stupid.''}
\end{quote}

Other complaints showed how interbank transfer systems can fail without clear accountability, such as when an international wire transfer sent by an elderly mother was deposited into the wrong account, and the involved institutions repeatedly redirected responsibility rather than recovering the funds. %Complaint narratives also revealed how authentication systems built around digital assumptions, such as mandatory mobile-phone verification, can block older adults from completing legitimate transfers even when they have access to other forms of verification.

\subsubsection{Debt and Lending Exploitation}
Financial harms related to debt and lending \added{(n=353)} are not unique to older adults, but complaint narratives show that they often take on sharper consequences in later life. Older adults may encounter these problems while trying to preserve housing stability or manage debt on fixed retirement income. In many cases, the harm did not arise only from the debt itself, but from the ways institutions pursued repayment or structured lending arrangements in ways that older adults found difficult to contest, escape, or absorb.

\textbf{Debt Collection Harassment.} Debt collection harassment \added{(n=177)}, such as repeated calls, intrusive contact, and implied liability, may directly affect older adults' mental and physical well-being. Many complaints described how debt collectors contacted older parents not because they were the primary borrowers, but because collectors were attempting to locate or pressure their adult children or other family members. In these cases, older adults were drawn into debt disputes they did not initiate and often did not understand, yet still experienced the stress, confusion, and disruption caused by the contact. One complainant described how a debt collector contacted his elderly mother-in-law, waking her from sleep and causing significant distress: 

\begin{quote}
    \textit{``The main reason for my complaint is that I received an email from my elderly mother-in-law. In that email and a subsequent phone call, she told me she had been awakened from a nap by a phone call from a man. She had no knowledge of the incident about which he was trying to contact me.''}
\end{quote}

%Complaint narratives also revealed how elderly co-signers were repeatedly pursued for repayment when children, grandchildren, or other relatives fell behind on loans or credit accounts. %These complaints illustrate how standard debt collection practices, though broadly used, can be particularly harmful for older adults because they transform financial pressure into sustained emotional unrest, physical disruption, and stress.

\textbf{Predatory Lending.} Predatory lending appeared to be significantly damaging to older adults in the complaint narratives \added{(n=176)}. %A key factor underlying these complaints is the power imbalance between lenders and older borrowers, %particularly when loans are marketed through aggressive sales tactics, time pressure, or complex refinancing and modification arrangements that are difficult to fully evaluate. 
In several complaints, older adults described being pushed into loans or loan modifications that appeared to offer relief but instead extended repayment periods, increased long-term costs, or introduced unclear charges that left them financially trapped. %These dynamics were especially damaging because many older adults were dealing with foreclosure risk, fixed retirement income, declining health, or limited time to recover from unfavorable terms. 
One complainant described how a mortgage modification, presented as assistance, instead extended the loan to forty years, added a large lien, and left them facing repayment well into old age, writing that they were ``not getting younger''. %Together, these narratives show how predatory lending in later life is often shaped by complex loan structures, opaque financial terms, coercive sales practices, and limited institutional accountability, all of which can leave older adults locked into costly financial obligations with little realistic path to reversal.

\subsubsection{Fraud}
Fraud in the complaint narratives \added{(n=225)} often involved deceptive practices that caused older adults to lose money, account access, or control over personal financial information. Complaint narratives suggest that these harms were shaped not only by fraudulent actors themselves, but also by financial systems that made it difficult to detect misuse early, recover losses, or distinguish legitimate assistance from exploitation.

\textbf{Credential Misuse.} \added{Credential misuse  involved the use of an older adult's ATM card, account credentials, or personal identifiers without permission or beyond the assistance they had authorized (n=162). The narratives described two situations. In the first, older adults informally gave a trusted person access for a specific purpose but subsequently reported that the person misused that access. This task-specific permission differs from formal financial authority granted through power of attorney or legal guardianship. One complainant described giving a trusted person an ATM card to purchase groceries, followed by substantial cash withdrawals:}

\begin{quote}
    \textit{\added{``During that year, I also gave this person my ATM card, so that they could do some grocery shopping etc, for me. I trusted them. They used my ATM card to withdraw money from the ATM, thousands of dollars a day at times.''}}
\end{quote}

\added{In the second situation, complainants described credentials or personal identifiers being stolen or used without any permission. These cases included alleged misuse by relatives, showing that a close relationship alone did not establish authorization. One complainant reported:}

\begin{quote}
    \textit{``For the last 8--9 years, my siblings and their friends ILLEGALLY use my Social Security numbers to commit Credit Card Frauds, especially American Express cards and Mail Thefts.''}
\end{quote}

\added{Across both situations, complainants reported that banks refused to help resolve the unauthorized transactions or account misuse. These narratives therefore described both the misuse of financial access or personal information and difficulties obtaining institutional assistance afterward.}

\textbf{False Promotion.} Another recurring form of fraud \added{(n=63)} involved misleading promotional offers that appeared attractive at first but later resulted in unexpected charges, altered terms, or benefits that were never actually delivered. Complaint narratives suggest that the harm often stemmed not only from the offer itself, but from inadequate disclosure of the actual terms, including hidden fees, short trial periods, non-refundable conditions, or long-term obligations. Older adults frequently described being told they were eligible for special upgrades, cashback, premium services, or favorable pricing, only to later discover that the terms were more restrictive or costly than represented. In one complaint, an older adult described:

\begin{quote}
    \textit{``A telemarketer contacted me and told me that I was eligible for a free upgrade to High Definition service. The telemarketer used unfair and deceptive marketing practices by telling me that I would also receive 3 months of premium movie channels at no charge. XXXX failed to adequately disclose the true nature of the deal in a manner that I could understand, which resulted in much higher prices, unauthorized charges and a requirement that I maintain the new rate for 2 years.''}
\end{quote}

\subsection{Social, Institutional, and Technological Conditions that Enabled or Compounded Older Adult Financial Abuse (RQ2)}
Beyond the initial forms of abuse identified in RQ1, the complaints revealed conditions that enabled these incidents, prolonged them, or made them difficult to resolve. Four conditions appeared across multiple abuse categories: institutional barriers to essential services and recourse, digital-first systems with inadequate alternative channels, fragile support for shared and delegated access, and asymmetric access to financial information. %These factors did not necessarily initiate the original abuse, but they often shaped whether older adults could detect, contest, or recover from it.

\subsubsection{Institutional Barriers to Essential Financial Services}
We have found that older adults frequently face systemic institutional barriers when trying to access essential financial services or resolve financial disputes. Complainants often reported receiving denials without explanations. Some explicitly attributed these decisions to assumptions about age, Social Security income, or their ability to manage financial products. Complainants described basic service requests being denied or ignored, often alongside dismissive treatment or referral to inaccessible channels. Age \added{(n=403)} also appeared as a form of financial gatekeeping, with institutions using assumptions about their financial stability or capabilities to deny access to better financial terms. Several complainants explicitly identified age as the only apparent reason for the denial of services. For example, one complainant described:
\begin{quote}
    \textit{``I called and asked to borrow on my equity and a man laughed at me and said ...We would never have approved you based on your social security income age. They prey on the old.''}
\end{quote}

Beyond these structural barriers, complaint narratives also revealed that older adults’ attempts to resolve financial disputes frequently failed due to institutional and procedural obstacles\added{, including excuses (n=49), unwillingness to help (n=155), and a lack of responsibility or options for resolution (n=122)}. Many complainants described persistent lack of response from financial institutions \added{(n=215)}, where repeated calls, emails, or formal complaints received little or no follow-up, leaving cases unresolved. Others reported continuous changes in institutional policies \added{(n=24)}, where eligibility criteria or procedural requirements shifted during the dispute process, making it difficult for older adults to pursue resolution. One complainant described how even when a bank employee acknowledged the issue, the institution invoked a sudden policy change to deny resolution, \textit{``The Branch Manager said she would look into this but called me back to advise that she couldn’t reverse the \$170.00 overdraft fees because there has been a change in policy resulting in our account being charged the fees''.} In several cases, institutions issued direct denials of requests \added{(n=88)}, rejecting disputes or appeals despite supporting documentation, often through generic responses that offered little explanation. Finally, some narratives described false accusations \added{(n=189)}, where institutions claimed that the older adult had authorized or initiated the disputed transaction, effectively shifting the burden of proof onto the complainant. %Together, these experiences illustrate how institutional barriers including unresponsive service channels, shifting policies, outright denial of requests, and disputed claims of authorization can prevent older adults from successfully resolving financial abuse or accessing essential financial services.

\subsubsection{Digital-First Systems Without Accessible Safety Measures}
We identified several factors that make digital-first financial systems especially challenging for many older adults. A key factor is the institutional default toward digital channels for routine financial management and dispute resolution \added{(n=28)}. \deleted{Many financial institutions now prioritize online portals, mobile apps, and automated service channels while reducing in-person or phone-based support. This design assumes that customers can easily navigate digital systems.}\added{Complainants described financial institutions relying on online portals, mobile apps, and automated service channels, sometimes with limited in-person or phone-based support.} The central problem was not simply that some older adults had less digital experience. Rather, when a digital channel failed or was difficult to use, institutions often provided no alternative for reviewing account activity or resolving the problem. Complaint narratives frequently described difficulties with setting up online banking, navigating financial websites, interpreting digital notifications, or recognizing phishing attempts. When financial services depend heavily on these platforms, older adults may miss important account communications, misunderstand transaction alerts, or unintentionally grant permissions to third parties. For example, one complainant described: \textit{``From the day I opened this account I have never been able to use the online app. could never get it to work. So could not look at my statements.''}

The COVID-19 pandemic acted as a contextual amplifier of these structural challenges by accelerating the shift toward digital-only financial services \added{(n=30)}. During lockdown, many bank branches reduced hours or closed entirely, forcing customers to rely on online platforms for essential financial tasks. %For older adults with mobility challenges, or discomfort with digital technologies, this transition effectively eliminated traditional avenues of support such as in-person assistance or direct communication with bank representatives. 
One complainant described how institutional policies implemented during the pandemic led to account closure due to inactivity:

\begin{quote}
    \textit{``After the credit alert, I received a letter stating...that my credit card was closed by the bank due to inactivity. As a loyal customer,..I find this unacceptable. Why would Comenity Bank choose to close my account during the time of the Covid pandemic when the stores were closed and I was unable to shop on site.''}
\end{quote}

\subsubsection{\deleted{Fragile} Designs for Shared and Delegated Financial Access}
The complaints show that financial systems designed to support shared or delegated access can unintentionally enable financial abuse. \deleted{Many services normalize joint accounts, power of attorney arrangements, caregiver managed payments, or shared credentials to assist with financial management.} \added{Financial assistance can involve institutionally recognized arrangements, such as legal guardianship and power of attorney, as well as informal practices such as credential sharing. Prior research documents credential sharing as a workaround when formal arrangements are difficult to use or do not adequately support the assistance older adults need~\cite{barber2025beyond,latulipe2022unofficial}.} Although these arrangements are often necessary for older adults who need help managing their finances,  \deleted{they often lack safeguards that ensure}\added{complainants described gaps in} transparency, oversight, or control for the primary account holder. \deleted{The narratives suggest that once access is granted, financial institutions usually treat the authorized person as a legitimate actor, even when that access is later misused. This design assumption that authorized access implies trustworthy behavior which creates opportunities for exploitation when trusted individuals misuse their privileges.}\added{The narratives describe cases where individuals misused previously granted financial access. These cases highlight how recognizing someone’s authority to access financial resources does not necessarily ensure appropriate use of that authority.} %\added{This design assumes that authorized users are trustworthy, creating opportunities for abuse when they misuse their access.}

A key factor behind this abuse is the lack of visibility and monitoring once financial access is shared. Many complainants described cases in which caregivers, children, or other relatives were initially granted access for assistance but gradually exploited that access without the older adult’s knowledge \added{(n=74)}. \deleted{In some cases, funds were withdrawn in small amounts over long periods to avoid triggering institutional detection systems. Because these individuals often had legitimate authorization or close proximity to the account holder, financial institutions were reluctant to intervene, leaving victims with limited avenues for recourse.} \added{Complainants also described unauthorized access by caregivers and difficulties obtaining institutional assistance afterward. One reported:  \textit{``My caregiver ... used my cell phone to send multiple withdrawals from my Citibank account to herself without my authorization. … Citibank honored the ATM withdrawals as fraudulent, but has ignored my numerous appeals to do the same with the withdrawals nor have they ever sent an explanation for their denials.''}} \deleted{One complainant described long-term misuse of personal information by relatives, stating:} \textit{\deleted{``For the last 8–9 years, my siblings and their friends ILLEGALLY use my Social Security numbers to commit Credit Card Frauds, especially American Express cards and Mail Thefts.''}}

%Another structural factor is the ease with which trusted individuals can obtain and use sensitive personal information within close relationships. Financial systems frequently rely on static identifiers such as Social Security numbers, driver’s license details, or other personal credentials to authenticate identity. When these identifiers are accessible to relatives or caregivers, they can be used to open accounts, apply for credit, or redirect financial resources without the older adult’s knowledge. For example, one complainant described: 

%\begin{quote}
   % \textit{I’m elderly and XXXX, currently my daughter is drug dependent and has been or may be using and opening accounts my account to funnel large amount of life insurance in my account.}
%\end{quote}

%Together, these narratives highlight how financial infrastructures that prioritize convenience and delegated access without built-in guardrails, auditing mechanisms, or clear visibility for the primary account holder can transform assistance-based relationships into pathways for financial abuse.

\subsubsection{Information and Knowledge Asymmetries}
The complaint narratives show how information and knowledge asymmetries between financial institutions and older adults can increase the risk of financial abuse. A key factor in many complaints is the complexity of financial agreements, which often include dense legal language, technical terminology, and layered conditions that are difficult to interpret. Financial products such as loans, credit agreements, service plans, and refinancing arrangements often require customers to understand detailed terms related to fees, eligibility criteria, expiration conditions, and non-refundable payments. For many older adults, especially those unfamiliar with evolving financial products, these agreements can be difficult to fully understand at the time of signing \added{(n=25)}. As a result, they may believe they are accepting one set of terms while the actual contract imposes additional restrictions or financial risks that were not clearly understood.

Another contributing factor is the lack of transparent disclosure and accessible explanation of financial terms \added{(n=98)}. Complaint narratives suggest that important conditions such as deadlines, penalties, non-usage clauses, or non-refundable payments are often embedded within lengthy documents. This imbalance in information places older adults at a disadvantage when negotiating or evaluating financial agreements. When disputes arise, institutions often rely on the formal wording of contracts, even when the complainant reports that the terms were never clearly explained during the agreement process. One complainant described:

\begin{quote}
    \textit{``At no time was I informed and categorically advised that I could lose the \$1800.00 as a result to Non-Usage, Had that been disclosed to me, I would Not have agreed to finance an additional \$1800.00.''}
\end{quote}

%Together, these complaints highlight how asymmetric access to financial knowledge, complex contractual structures, and limited transparency in financial disclosures can create environments where older adults are more likely to misunderstand financial obligations or agree to terms that expose them to unexpected financial risks.

\subsection{Impacts of Financial Abuse on Older Adults (RQ3)}
Although the complaint narratives focused mainly on the abuse event itself, they still revealed important consequences for older adults. In many cases, these impacts were not described in detail\added{, and not all complaints mentioned any consequences}, likely because complainants used the CFPB platform to report the immediate problem and seek resolution rather than reflect on its aftermath. Even so, we identified recurring patterns showing that financial abuse often extended beyond monetary loss. These impacts included threats to basic needs, growing financial strain, erosion of trust, autonomy, and privacy, physical burdens linked to dispute resolution, and sustained emotional distress with cognitive overload.

\subsubsection{Precarious Basic Needs and Compounding Financial Strain}
One of the clearest consequences of financial abuse was the way it pushed older adults closer to financial hardship by disrupting their ability to meet basic needs \added{(n=448)}. \deleted{While financial loss is a common outcome of abuse across age groups, its effects were often more immediate and harder to absorb for older adults, many of whom relied on fixed incomes, limited savings, or a small number of financial resources.}\added{Complaint narratives illustrate how financial losses were difficult to manage for older adults who relied on fixed incomes, limited savings, or a small number of financial resources.} Complaint narratives described how abusive charges, predatory loan terms, account disruptions, withheld benefits, and unexpected payment obligations left them unable to cover essentials such as housing, food, medication, utilities, and insurance. In many cases, the initial abuse did not remain isolated; instead, it triggered additional consequences such as late fees, overdraft penalties, debt collection, or mounting repayment demands, further intensifying financial strain. One complainant mentioned: 
\begin{quote}
\textit{“I applied for a cash loan from Lending Club but was unaware that they would make me pay \$610.00 per month with an APR of 22,99\%. I can not afford to pay them that large amount as I wont be able to put food on the table or keep a roof over my head.”} 
\end{quote}

\subsubsection{Erosion of Trust, Autonomy, and Privacy}
Financial abuse often caused harm beyond financial loss by undermining older adults’ trust, autonomy, and privacy. Many complainants reported becoming less trusting of financial institutions, service providers, and even family members after experiencing account misuse, fraud, or repeated dismissal of their concerns \added{(n=87)}. This loss of trust was especially significant in later life, when many depend on a smaller set of institutions and relationships to manage finances and healthcare. Abuse also reduced autonomy by forcing older adults to rely on others to navigate disputes, regain account access, or interpret complex financial processes, even when they had previously managed these matters independently. In addition, complaint narratives revealed repeated privacy violations \added{(n=9)}, including unauthorized use of personal information, intrusive debt collection, unsolicited marketing, and unwanted surveillance around the home. One complainant described:

\begin{quote}
    \textit{``I’m didnt know that collections not from original creditor could keep harassing me plus invading my privacy with out even letting me know. I caught a lady starting to take pictures of my house yesterday... trying to take pictures of my home which invaded my privacy.''}
\end{quote}
%Together, these complaints illustrate how financial abuse can reshape older adults’ relationships with institutions and other people by weakening trust, reducing independence, and exposing personal information and private life to unwanted intrusion.

\subsubsection{Physical Strain from Financial and Administrative Stress}
Financial abuse often imposed major physical burdens \added{(n=75)} on older adults by forcing them to navigate dispute resolution processes that were difficult to manage. Tasks such as visiting a bank branch, mailing documents, and standing in line may be inconvenient for any consumer, but they were often physically taxing for older adults. In some cases, they may prefer in-person visits because they want direct clarification, do not trust digital systems, or need human assistance with complex issues. However, the narratives show that when institutions required repeated visits, document submissions, or multiple rounds of in-person verification, what began as a reasonable preference or one-time task became physically exhausting and hard to sustain. In some cases, institutions required branch-only procedures even when complainants had serious mobility constraints or lived in care facilities. One complainant mentioned: 
\begin{quote}
    \textit{``I have an account at the US Bank. Im XXXX, living in an elderly care home. Im physically only able to travel very short distances by using a wheel chair. I have been trying to get money transferred from this US Bank account to my account. The US Bank is refusing to make this possible. They claim the only procedure is a wire-transfer which requires a visit to a branch in person in the US. Clearly this is no option.''}
\end{quote}

\subsubsection{Sustained Emotional Distress and Cognitive Overload}
Financial abuse often produced prolonged emotional \added{(n=231)} and cognitive \added{(n=88)} consequences for older adults. Some complainants described feeling overwhelmed, humiliated, fearful, or mentally exhausted as they tried to understand what had happened and navigate confusing institutional processes. These impacts were often intensified in later life, when financial abuse could challenge long-held identities tied to independence, responsibility, and competence in managing one’s own affairs. For some older adults, the abuse itself was cognitively disorienting; for others, the greater burden came from having to track documents, interpret complex explanations, remember timelines, and repeatedly explain the same issue across multiple interactions. One complainant linked institutional failure directly to emotional harm, writing: \textit{``I was a victim of fraud and ELDER ABUSE, Wells Fargo bank failed to recognize several red flags... this has caused severe distress and financial ruins... I feel I was not profiled enough to see that I was in distress as an elderly woman.''} %Complaint narratives also reflected shame, self-blame, and embarrassment, particularly when the abuse involved deception or exploitation by someone trusted.

\section{Discussion}
    \subsection{Interdependence and Trust: Rethinking Financial Systems for Shared Decision Making}
\label{subsec:interdependence}
Our findings show that older adult financial abuse often occurred within relationships  \added{intended} \deleted{that were meant} to provide support. Family members, caregivers, guardians, and other trusted people had access to their financial accounts, documents, or personal information to help with everyday tasks, \added{including managing technology, navigating digital risks, understanding healthcare information, and making decisions. These arrangements reflect broader patterns of interdependence in later life~\cite{murthy2021individually,mcdonald2021citizens,mentis2020illusion,piper2016technological,pel2021barriers,hwang2020exploring,miller2016partners}.}

However, \added{interdependence can} create an important tension between support, autonomy, privacy, and protection. 
%\deleted{Prior HCI research on online safety and cognitive change has shown that older adults and their partners often prefer to manage risks collaboratively, drawing on long-standing relationships, shared histories, and established divisions of responsibility~\mbox{\cite{mentis2020illusion,mcdonald2021citizens,khoo2025negotiating,mendel2019my}}. Yet the same literature shows how well-intentioned assistance can become restrictive or surveillance-oriented when one person gains too much control or when the person receiving support has limited ability to participate in or revise decisions.}
\added{Prior HCI research on online safety and cognitive change has shown that collaborative support from trusted people can help older adults manage risks, but it may lead to unwanted monitoring or limit their control over decisions~\cite{mentis2020illusion,mcdonald2021citizens,khoo2025negotiating,mendel2019my}.} Similar tensions around shared decision-making, agency, and support have been examined in healthcare, caregiving, accessibility, and assistive technology~\mbox{\cite{johnson2026supporting,dai2023cognitive,erazo2015design,qiu2024managing,mendel2019my}}. Our findings bring this tension into the financial context \added{by showing how access provided for financial assistance can be misused later, limiting older adults’ control over their finances and making it difficult to challenge helpers’ actions.} 
%\deleted{Together, they suggest that interdependence itself is not the problem. Rather, the challenge is to support necessary assistance while preserving meaningful participation, privacy, autonomy, and the ability to change how that assistance is provided.} 
\added{Together, they suggest that financial systems should support necessary assistance while preserving older adults’ participation, privacy, and autonomy, including clear ways to review, adjust, and challenge how others act on their behalf.}

%\added{The complaints in our dataset show that older adults rely on their on family or trusted close people to manage their financial activity.} \added{But} trust can change over time. Someone who was once authorized helping with financial tasks may later misuse that position~\cite{havens2024proxy,latulipe2022unofficial}. However, previous work has shown that financial institutions treat this authorization as a stable condition and every action of the trusted person as legitimate and may not account for the purpose or intent behind them~\cite{latulipe2022unofficial,havens2024proxy}. Our taxonomy also points to the same challenge through reported misuse of formal delegation, including guardianship and power of attorney.

%\deleted{We extend prior work on shared financial activity by showing what can happen when supportive relationships change, or are misused.} 
\added{Moreover, our} findings point to an important difference between one-time authorization and ongoing consent as trust and \added{relationships} can change over time. %\added{The complaints in our dataset aligns with prior work~\cite{latulipe2022unofficial,barber2025beyond,havens2024proxy} by repeatedly showing that older adults rely on their on family or trusted close people to manage their financial activity.} trust can change over time. 
Someone who was once \added{authorized to help} with financial tasks may later \added{break that trust by} misusing that position~\cite{havens2024proxy,latulipe2022unofficial}. 
%\added{Our findings highlight that permission to provide financial assistance does not necessarily extend to every later action. \citet{latulipe2022unofficial} and \citet{barber2025beyond} examined how close others help older adults with banking, including through informal access that financial institutions do not adequately support. Our findings build on this work by connecting reported misuse of trusted access with difficulties contesting transactions and obtaining institutional help. These experiences also require a distinction between formal authority, informal permission for a task, and access obtained without permission. Power of attorney and guardianship differ from sharing account details for assistance, while stolen credentials involve no permission. \citet{havens2024proxy} found that older adults valued a proxy account with clear limits on what a helper could do. Our findings support this approach while highlighting the need for ways to contest misuse when a helper acts beyond the permission given.} 
However, \added{previous work has shown that} many financial systems \added{may} treat authorization as a stable condition \added{and every action of the authorized person as legitimate, without accounting for the purpose or intent behind them}~\cite{latulipe2022unofficial,havens2024proxy}. \deleted{Once access is granted, the system may treat every subsequent action of that person as authorized and may not account for the purpose or intent behind them.} \added{Our taxonomy illustrates this concern through reported misuse of formal delegation such as guardianship and power of attorney. These cases highlight a distinction between recognizing someone’s authority and determining whether their actions represent an appropriate use of that authority.}

%\added{However, this assistance can also take place outside formal arrangements. \citet{latulipe2022unofficial} and \citet{barber2025beyond} have found that when financial institutions do not adequately support help from family members or other trusted people, older adults share financial credentials to obtain the assistance they need. Similar cases appeared in our taxonomy, where older adults shared account credentials through informal arrangements and later reported misuse of that access. Complainants then faced difficulties obtaining help from the financial institutions as these arrangements were not legally recognized. This reveals a mismatch between the system assumption and real life financial experiences. Financial infrastructure is still designed around an individual centered model of use~\cite{latulipe2022unofficial,barber2025beyond}: one clear boundary between authorized and unauthorized action. But our findings show that in reality, the financial activity in later life is much more complex involving both formal and informal delegation. When systems fail to recognize these complex dynamics, they can unintentionally create opportunities for abuse. A transaction made by a stranger may be flagged as suspicious, but a transaction made by a relative with access may not. These types of abuse become harder to detect because the system is not designed to interpret that.}

\added{However, such assistance may occur outside formal arrangements. \citet{latulipe2022unofficial} and \citet{barber2025beyond} describe how older adults may share financial credentials to obtain assistance that financial institutions do not adequately support. Our taxonomy includes similar cases where older adults reported credential misuse and subsequently faced difficulties obtaining help from financial institutions.} This reveals a mismatch between system assumptions and real-life financial experiences. Financial infrastructure is still designed around an individual-centered model of use\mbox{~\cite{latulipe2022unofficial,barber2025beyond}}: one account holder, one decision maker, one clear boundary between authorized and unauthorized action. But our findings show that in reality, financial activity in later life is much more complex, \added{involving both formal and informal delegation}. 
%\deleted{These activities are often shared, mediated, delegated, or assisted.} 
When systems fail to recognize these \added{complex} relational dynamics, they can unintentionally create opportunities for abuse. A transaction made by a stranger may be flagged as suspicious, but a transaction made by a relative with access may not. \added{Our findings indicate that} these types of abuse become harder to detect because the system is not designed to interpret that. \added{Therefore, such experiences can damage not only interpersonal trust and autonomy when someone relied upon for assistance misuses that position, 
but also institutional trust when financial organizations fail to prevent misuse or provide legitimate support.} %\added{Our taxonomy and analysis of contributing conditions offer complementary views of these experiences. Earlier work classifies fraud by scheme~\cite{beals2015framework} or distinguishes stranger fraud from exploitation by trusted people~\cite{deliema2018elder}. Our taxonomy organizes reported financial experiences, while our analysis of contributing conditions examines problems across those categories. Together, they draw attention to how shared access and barriers to recourse shape reported abuse, alongside the type of incident. This helps identify design needs beyond detecting a suspicious transaction.}

\deleted{This tension also has implications beyond monetary loss. When trusted access is misused, older adults may lose control over who can act on their behalf and what those people are allowed to do, affecting their autonomy\mbox{~\cite{latulipe2022unofficial,havens2024proxy}}. The impacts mentioned in the complaint narratives similarly states that such experiences can also damage interpersonal trust and autonomy when someone relied upon for assistance misuses that position, as well as institutional trust when financial organizations either fail to prevent misuse or obstruct legitimate support. Preserving trust and autonomy does not require eliminating assistance or returning to an individual-centered model of financial management\mbox{~\cite{bennett2018interdependence,mcdonald2021citizens}}. Instead, they can be understood as retaining meaningful control within relationships of support.}

\added{Moreover, }these \added{financial} challenges are not exclusive to older adults. \added{Financial abuse is one example of the many risks that at-risk users face when systems are built for an ``average" user~\cite{warford2022sok}.} People with disabilities and others who encounter inaccessible financial technologies may also rely on trusted assistance and face risks associated with shared access~\cite{johnson2026supporting,dai2023cognitive,erazo2015design,qiu2024managing}. \added{\protect\citet{muuo2025financial} documented accounts of trusted intermediaries taking money from people with disabilities. \citet{ghaderi2024exploring} found that people with intellectual disabilities sometimes viewed a support worker’s limits on their spending as helpful and sometimes as controlling. Research on intimate partner financial abuse examines misuse of shared access~\cite{bellini2023paying} and how prior financial interactions between partners complicated later disputes~\cite{bhattacharya2024shortchanged}. Together, these findings highlight tensions between receiving assistance and retaining control over one’s finances when others have access to provide support.}  
%\deleted{In later life, however, these arrangements may intersect with retirement income, public benefits, healthcare, housing, and long-term care.} 
\added{In our study, these concerns arise within later-life financial arrangements involving retirement income, public benefits, healthcare, housing, and long-term care.} This makes failures of delegated access especially consequential without implying that older age itself produces incapacity~\cite{vines2015age}.

\added{Therefore, our findings highlight the need for financial systems to support both assistance and recovery after misuse while preserving older adults’ control and autonomy. Rather than blaming older adults for trusting others or sharing access informally, systems should better accommodate interdependence through clear mechanisms for managing shared access, delegated authority, privacy, and changing consent.} 
%\deleted{The key issue is not whether older adults should rely on others, but whether financial systems can support such interdependence while preserving control and responding when trust changes. This shifts attention away from blaming older adults for trusting the wrong person and toward understanding how financial systems represent shared access, delegated authority, privacy, and changing consent.}

\subsection{Reframing Digital Convenience for Older Adults through Access and Recourse}
Our findings suggest that older adult financial abuse is shaped not only by interpersonal manipulation but also by \added{barriers in} digital financial systems. Some complainants described difficulty using online banking, mobile apps, digital notices, or other online services. In several cases, these problems made it harder to review account activity, understand changes, or respond when something went wrong. This suggests that digital convenience can also create barriers when financial services depend too heavily on one way of accessing information or support~\cite{phelan2023financial}. \added{\protect\citet{jin2022used} found that older adults combine physical and digital banking based on their benefits and difficulties. Our findings reinforce the importance of offering multiple access channels while showing how access barriers can complicate efforts to seek help. Thus, digital convenience depends on the availability of usable alternatives when a preferred channel fails.}

\deleted{A key issue is that many digital financial systems appear to assume an “ideal user” ~\cite{jin2022used}. This user checks accounts regularly, reads notifications immediately, understands technical and legal language, and can navigate apps, websites, verification steps, and dispute processes with ease. The complaint narratives suggest that this model does not reflect many older adults’ actual experiences.} 
%\deleted{These complaints}
\added{Our findings also} show how digital financial systems can place substantial responsibility on older adults to notice, understand, and respond to important account information. This issue becomes especially important when \added{receiving a notification does not necessarily lead to understanding it}.
%\deleted{systems prioritize notification over comprehension\mbox{~\cite{bashir2015online,zhu2025don}}} \deleted{The complaint narratives suggest that many institutions appear to assume that sending an email, text, or app alert is sufficient\mbox{~\cite{iqbal2010notifications,pielot2014situ,warnock2013multiple}}.}
\added{\protect\citet{iqbal2010notifications} found that users valued notifications for awareness despite their disruption, while \citet{warnock2013multiple} showed that notification modality affected older users' response times. We extend this work by drawing attention to what happens after a notification is received: whether users understand its meaning and know how to act when harm is suspected.} \deleted{Although it may be difficult for institutions to know whether a notification was read, understood, or acted upon, that does not make comprehension less important. For older adults, understanding a notification can be essential for recognizing and responding to harmful account activity~\cite{jin2022used}.} \added{Our findings suggest that notification} delivery alone should not be treated as evidence of informed awareness. \deleted{A notification may arrive and still fail to serve as a meaningful warning.} A \replaced{notification}{warning} only helps if the user can notice it, understand the risk, and know what to do next. This is especially important for high-risk events such as account changes, large transfers, new charges, or changes in payment terms.

%\deleted{Our findings also highlight the role of fine print and complex digital agreements in creating this issue.} 
\added{Beyond notifications, our findings highlight how fine print and complex digital agreements can make important financial information difficult to understand and use.} \added{Prior work on online disclosures and privacy information has examined related difficulties with lengthy and legalistic materials}~\cite{kitkowska2022online,bashir2015online,van2024privacy}. In digital-only systems, users may need to scroll through long documents, move across multiple pages, follow links, or read small and unfamiliar text. As a result, information may be technically available but practically inaccessible~\cite{akter2023if,akter2025beyond,kameswaran2023advocacy}. \added{Our findings highlight these difficulties in financial disputes, where understanding terms and procedural requirements is essential to challenging decisions. Thus, disclosures should be evaluated not only for their availability but also for their accessibility and understandability.} \deleted{Several complaints suggest that %\added{described} 
important terms, procedural conditions, or policy changes were embedded in dense and difficult-to-understand materials. Moreover, the complaints show that some users %\added{Some complainants also} 
felt they did not receive enough clear and useful information before making a financial decision. The issue is not only complexity but also accessibility. Fine print can be inaccessible because it is lengthy, legalistic, and digitally fragmented.} \deleted{In this way, accessibility and institutional barriers work together. Fine print and lengthy disclosures then function less as tools for informed participation and more as mechanisms that protect institutions after the abuse\mbox{~\cite{wagner2023privacy}}.} 
%\deleted{This suggests that digital financial systems should not be evaluated only in terms of speed, convenience, or efficiency. They should also be evaluated in terms of visibility, accessibility, and recourse.}

%\deleted{Prior HCI work has shown that older adults can face barriers in digital banking and that design should support different levels of experience and different ways of using technology~\cite{jin2022used}. Our findings extend this work by showing how these barriers can matter during financial harm.}
\added{Financial barriers can persist even after older adults identify abuse or fraud. %Recourse requires more than access to a reporting form. 
\citet{chanenson2026didn} found that people affected by financial scams wanted help understanding what happened and deciding what to do next, often while under financial pressure. \citet{thomas2026understanding} found that people seeking digital privacy, safety, and security help on Reddit requested explanations, guidance on next steps, technical assistance, and emotional reassurance. Similarly, our findings highlight older adults’ difficulties responding to financial harm due to unclear communication, denied requests, and limited institutional support.  Therefore, we argue that digital financial systems should help users make sense of their situation, understand the next steps, and continue seeking resolution.}
%\deleted{The issue is not only whether someone can use a financial service during normal use. It is also whether they can notice a problem, understand what happened, and act quickly enough to protect themselves or seek help}%\added{, but also whether they can recognize a problem and obtain meaningful help when something goes wrong} 
%\deleted{People seeking help for digital safety and security often need not only technical solutions, but also support in making sense of what happened, deciding what to do next, and managing the emotional effects of the experience~\cite{thomas2026understanding}.} 
%\deleted{Digital financial systems therefore should be judged not only by convenience and speed, but also by whether users can understand important information and act on it}
%\added{should therefore be evaluated not only in terms of speed, convenience, or efficiency, but also by whether users can understand important information, obtain a clear response, and pursue recourse}. 
%\deleted{Financial safety depends on more than providing access to a digital service. It also depends on whether people can recognize risk, make sense of what is happening, and find a usable path to support when problems occur.}

\subsection{Design Recommendations}
Our findings point to specific ways financial systems and interfaces could better support older adults before, during, and after financial harm. Rather than focusing only on transaction-level fraud detection, financial systems can also support safer delegation, clearer risk communication, multiple ways to get help, and lower-burden recovery.

\textbf{Design delegated access around tasks, limits, and change over time.} \deleted{Our findings show that older adults rely on family members, caregivers, guardians, or other trusted people for financial help. However, delegated access is often treated as broad and stable, even when a person needs help with only certain tasks or when relationships change over time. Financial systems should therefore support more flexible forms of delegated access\mbox{~\cite{havens2024proxy,wolff2022shared}}.}
\added{Our findings suggest that financial systems should support more flexible forms of delegated access. Earlier work proposed a Helper Card for limited delegation~\cite{dunphy2014designing}, evaluated proxy-account controls~\cite{havens2024proxy}, and recommended formal support for unofficial helpers~\cite{barber2025beyond}. Our findings reinforce these approaches while emphasizing what happens after misuse: users also need ways to contest a helper's actions and obtain institutional assistance.}

%\replaced{Building on these approaches, we suggest replacing full access with granular, user-defined permissions that limit }
\added{Rather than giving someone full access, systems could allow account holders to decide what kinds of actions another person can perform and place limits on more}
sensitive activities such as adding new payees, opening new accounts, changing recovery
information, or making transfers above a chosen amount~\added{\cite{dunphy2014designing,havens2024proxy}}. Systems could also make delegated access more \replaced{transparent}{visible} by showing who has access, what they are allowed to do, and how that access has been used~\added{\cite{dunphy2014designing}}. \replaced{Since}{Because} trust and support needs can change, users should also be able to review or revise permissions over time\added{, consistent with prior work on limiting the duration of delegation and supporting revocation~\cite{dunphy2014designing}}. 
%\replaced{For unusual or higher-risk activity}
\added{Also, if a helper's activity changes in a way that appears unusual or higher risk}, systems could ask for additional confirmation through a separate channel. These features would support shared financial activity without treating assistance itself as suspicious. %\added{Users should be able to see permissions and activity, change or withdraw informal access, and report actions beyond the help requested. Sensitive actions could require confirmation through a user-selected channel.}
At the same time, these features should work alongside valid legal arrangements and should not make legitimate assistance harder to use. \added{Both our findings and prior work~\cite{havens2024proxy,bellini2023paying,bhattacharya2024shortchanged} suggest that some users need continued assistance while others need to end unsafe access. Confirmation and recovery channels should therefore account for whether the helper controls the user's device or account.}%\deleted{The goal is to support shared financial activity while preserving the account holder's control over important decisions.} 

\textbf{Turn high-risk alerts into actionable risk explanations.}  %\deleted{Our findings show that an alert can be delivered without helping a user understand why it matters. Financial interfaces should therefore make high-risk events easier to interpret and act on.}
\added{Building on research on notification awareness and modality~\cite{iqbal2010notifications,warnock2013multiple}, our findings motivate connecting financial alerts directly to explanations of consequences and available actions.}
For important account changes, the interface could explain what changed, why it matters, and what the user can do next. For example, instead of showing only ``A new payee was added,'' the interface could explain that a new account can now receive money, show who made the change, and provide clear actions such as \textit{Review}, \textit{Pause}, or \textit{Report}. Similar designs could be used for large transfers, changes to recovery information, new recurring payments, account holds, or loan modifications.

%\deleted{Financial agreements could also use layered disclosure~\cite{kitkowska2022online}.} 
\added{\protect\citet{kitkowska2022online} found that simplified terms presented with relevant imagery improved awareness in an online-shopping study. Financial agreements could adapt this approach by presenting key consequences before the full terms.} Before showing the full legal text, the interface could summarize the main practical effects of the agreement, including the monthly payment, total repayment period, added fees, cancellation rules, and what happens if the user stops using the service. 
%\deleted{For especially consequential actions, a short review step before completion could give users another opportunity to notice mistakes or unwanted changes~\mbox{\cite{yusof2022electronic}}. This gives users a clearer chance to review an action before harm occurs rather than relying only on a later notification.}
\added{For consequential actions, a short review step could highlight these effects before completion. Summaries should remain consistent with the full terms, and extra confirmation should not obstruct routine tasks.}

\textbf{Design accessible and alternate reporting channel\added{s}.} Our findings show that digital-first systems can become especially difficult when the same digital channel is also required to resolve the problem. %\deleted{Prior work has also identified challenges in older adults' use of digital banking~\cite{jin2022used}.} 
\added{\protect\citet{jin2022used} found that older adults combined physical and digital banking. Our findings extend this emphasis on channel choice to reporting and recovery, where switching channels should not require users to restart a dispute.} Financial systems should therefore avoid making one interface or device the only route to essential help.
\added{For example, }if a user cannot complete identity verification in an app, the interface should clearly offer another supported path, such as a phone call, branch visit, secure document submission, or assisted verification.  High-risk alerts could also be available through a user-selected channel such as an app, text message, email, phone call, or paper mail. The goal is not to send every alert through every channel, but to give users a reasonable choice in how they receive and respond to important information.

Accessibility and usability testing should also evaluate the whole financial task rather than a single interface element. For example, an institution should not only test whether a dispute form is technically accessible. It should test whether a user can find where to report the problem, understand what evidence is needed, submit the evidence, check the case status, and respond when more information is requested. This shifts accessibility from feature-level compliance toward successful completion of important financial tasks~\cite{masood2025unveiling}.

\deleted{Offering multiple channels does not by itself ensure accessibility. Phone systems, branch visits, paper forms, and digital interfaces each create different barriers. Institutions should therefore test whether users can complete the full reporting and recovery process across channels, including transitions between them.}

\textbf{Make recourse visible, stable, and easier to continue.} 
Our findings show that the recovery process itself can add burden. Prior work on administrative burden shows that institutional processes can create learning, compliance, and psychological costs~\cite{moynihan2015administrative}. Research on elder abuse has also shown that seeking institutional help can itself be difficult~\cite{clarke2016access,phelan2023financial}.
\added{Therefore, }financial institutions could provide a persistent case workspace for serious disputes. This interface could show the original complaint, the current case status, the assigned case handler or team, documents already submitted, upcoming deadlines, what information is still needed, and the reason for any decision. This could reduce the need for users to repeatedly explain the same situation or guess what stage the case is in. The process should also remain stable once a case begins. If the institution changes a documentation requirement, deadline, or process step, the case workspace could clearly show what changed and why. Serious cases involving shared access, disputed authority, or repeated failed resolution could also be routed to a consistent specialist team rather than being passed between unrelated agents.

Finally, financial protection should avoid creating new harm while a dispute is being reviewed. A full account freeze may prevent further loss, but it may also block money needed for rent, medication, food, or care. Institutions could explore ways to preserve limited access to verified essential payments while restricting disputed transactions. Cases involving retirement income, public benefits, housing, or healthcare could also be flagged for faster review when delay may create serious consequences. These mechanisms would require careful security and policy review, but our findings suggest that financial safety should consider both preventing further loss and preserving access to essential resources.

\section{Limitations and Future Work}
    %\replaced{We acknowledge several limitations of our study.}
\added{Our study has several limitations.} CFPB complaints represent reported experiences rather than the full prevalence of financial abuse involving older adults. Because complaints are voluntary, the dataset is more likely to include people who know about the CFPB and have the time, language skills, digital access, and ability to file a complaint. Older adults who face barriers to reporting may therefore be underrepresented. The data also come only from the United States and are shaped by U.S. financial products, regulations, institutions, and reporting practices. \added{In particular, findings involving Social Security benefits and health-insurance disputes reflect U.S. institutional arrangements and may not apply in the same way in countries with different public benefit and healthcare systems. Broader concerns about access, comprehension, and recourse may be relevant elsewhere, but our data do not establish their extent or form across countries. Applying our design recommendations in other settings therefore requires attention to local financial services, regulations, and available support.}

The narratives provide only the complainant's account and cannot be independently verified or clarified through follow-up questions. We also do not know complainants' prior financial knowledge, familiarity with financial products, or understanding of specific terms and procedures. We therefore do not use the narratives to judge whether a complainant correctly understood a financial product or whether an allegation was legally valid. Some complaints were also written during stressful or unresolved situations and contain strong emotional language. We treat this language as part of how complainants described their experiences, not as evidence of the severity or factual accuracy of an event. CFPB redactions and limited demographic information also prevent us from examining how factors such as disability, race, gender, income, education, or other identities shape these experiences.

\deleted{Our methodological approach has additional limits.} \added{Moreover, our} classifier may miss complaints where older adulthood is expressed only indirectly, and errors in the curation pipeline may affect which cases appear in the final dataset. Human validation reduced this risk, but the dataset should not be treated as a complete record of older adult financial abuse. Our qualitative analysis also focuses on 1,500 complaints from the larger curated dataset. Although we monitored thematic saturation, additional patterns may exist outside this sample.
\added{Therefore, }future work should examine other countries and complaint systems and combine complaint analysis with interviews, surveys, or participatory research involving older adults, caregivers, financial workers, and advocates. These methods could provide richer context about financial knowledge, relationships, decision-making, and experiences with institutional response.

Finally, the design recommendations in this paper are grounded in the complaint narratives but have not yet been evaluated. Future work should co-design and test these ideas with older adults and other stakeholders, including approaches for delegated access, risk communication, accessible support channels, and lower-burden recourse. Our curated dataset can also support future work on finer-grained abuse detection, temporal patterns, and other forms of financial harm.

\section{Conclusion}
    We analyzed CFPB complaint narratives to examine how financial abuse involving older adults is reported and experienced. Using an LLM-assisted curation pipeline, we identified 3,832 relevant complaints and conducted qualitative analysis on a stratified sample. Our findings identify recurring harms involving delegated financial authority, public benefits and entitlements, late-life needs, account disruptions, debt and lending, and fraud. Across these cases, institutional procedures, digital-first services, and information barriers often made harm harder to recognize, contest, or resolve. We argue that financial abuse involving older adults should be understood as a social problem, not only a fraud-detection challenge. Based on these findings, we outline design directions for safer delegated access, clearer and more actionable risk communication, multiple paths to support, and lower-burden recourse. Our curated dataset provides a foundation for future computational and human-centered research on safer financial systems for older adults.

\begin{acks}
We thank Khandokar Md. Nayem for their valuable guidance during the development of the LLM-assisted dataset curation pipeline. We also thank the Associate Chairs and reviewers for their constructive feedback and suggestions, which helped improve the manuscript.
\end{acks}

\bibliographystyle{ACM-Reference-Format}
\bibliography{sample-base}

\onecolumn
\appendix

\section{Taxonomy of Older Adult Financial Abuse Types}
\label{app:taxonomy}
\begin{table}[!ht]
\caption{Taxonomy of financial abuse reported in the 1,500 qualitatively coded complaints concerning older adults. Counts and percentages show the distribution of high- and low-level abuse types within the coded sample. Each complaint is represented by one primary low-level abuse type and its corresponding high-level category. Percentages describe the distribution within the qualitative sample and should not be interpreted as population prevalence.}
\label{tab:abuse_taxonomy}
\centering
\small
\setlength{\tabcolsep}{4pt}
\renewcommand{\arraystretch}{2.1}

\begin{tabularx}{\textwidth}{|
    >{\raggedright\arraybackslash}p{3.0cm}|
    >{\raggedright\arraybackslash}X|
    >{\raggedright\arraybackslash}p{3.7cm}|
    >{\centering\arraybackslash}p{1.1cm}|
    >{\centering\arraybackslash}p{1.75cm}|
}
\hline
\textbf{High-Level Category} &
\textbf{Description} &
\textbf{Low-Level Abuse Type} &
\textbf{\textit{Count}} &
\textbf{Percentage (\%)} \\
\hline

\multirow{2}{3.0cm}{Late-Life Needs\\
(\textit{n}=399; 26.6\%)} &
\multirow{2}{=}{Abuse involving financial products or obligations connected to housing stability, healthcare, and other essential later-life needs.} &
Mortgage and Foreclosure &
289 & 19.3 \\
\cline{3-5}
& & Medical Expenses and Insurance Coverage &
110 & 7.3 \\
\hline

\multirow{2}{3.0cm}{Debt and Lending Exploitation\\
(\textit{n}=353; 23.5\%)} &
\multirow{2}{=}{Collection or lending practices that complainants described as coercive, misleading, unaffordable, or difficult to reverse.} &
Debt Collection Harassment &
177 & 11.8 \\
\cline{3-5}
& & Predatory Lending &
176 & 11.7 \\
\hline

\multirow{2}{3.0cm}{Fraud\\
(\textit{n}=225; 15.0\%)} &
\multirow{2}{=}{Alleged deception or unauthorized use of personal information, accounts, or financial offers.} &
Credential Misuse &
162 & 10.8 \\
\cline{3-5}
& & False Promotion &
63 & 4.2 \\
\hline

\multirow{2}{3.0cm}{Account-Related Disruptions\\
(\textit{n}=202; 13.5\%)} &
\multirow{2}{=}{Institutional restrictions or transaction failures \added{in which inadequate institutional responses } \deleted{that} prevented older adults from accessing or moving their money.} &
Bank Account Freeze and Closure &
132 & 8.8 \\
\cline{3-5}
& & Unsuccessful Transactions &
70 & 4.7 \\
\hline

\multirow{2}{3.0cm}{Delegated Financial Authority\\
(\textit{n}=191; 12.7\%)} &
\multirow{2}{=}{Harms arising when delegated authority was allegedly misused or when institutions failed to recognize legitimate authority.} &
Power of Attorney &
113 & 7.5 \\
\cline{3-5}
& & Legal Guardianship &
78 & 5.2 \\
\hline

\multirow{2}{3.0cm}{Public Benefits and Entitlements\\
(\textit{n}=130; 8.7\%)} &
\multirow{2}{=}{Disruptions involving income, protections, or financial relief associated with older age.} &
Social Security &
83 & 5.5 \\
\cline{3-5}
& & Elder Tax Exemptions &
47 & 3.1 \\
\hline

\end{tabularx}
\Description{\added{Taxonomy table listing six high-level categories of financial abuse among 1,500 coded complaints, with a description of each category and the count and percentage of its two low-level abuse types. Late-Life Needs accounts for 399 complaints (26.6\%): Mortgage and Foreclosure, 289 (19.3\%), and Medical Expenses and Insurance Coverage, 110 (7.3\%). Debt and Lending Exploitation accounts for 353 (23.5\%): Debt Collection Harassment, 177 (11.8\%), and Predatory Lending, 176 (11.7\%). Fraud accounts for 225 (15.0\%): Credential Misuse, 162 (10.8\%), and False Promotion, 63 (4.2\%). Account-Related Disruptions accounts for 202 (13.5\%): Bank Account Freeze and Closure, 132 (8.8\%), and Unsuccessful Transactions, 70 (4.7\%). Delegated Financial Authority accounts for 191 (12.7\%): Power of Attorney, 113 (7.5\%), and Legal Guardianship, 78 (5.2\%). Public Benefits and Entitlements accounts for 130 (8.7\%): Social Security, 83 (5.5\%), and Elder Tax Exemptions, 47 (3.1\%).}}
\end{table}

\end{document}